\documentclass[12pt]{article}
\usepackage{tabularx}
\usepackage{amsmath,amsopn,amssymb,amsfonts}
\usepackage{amsthm}
\usepackage{epsfig}
\usepackage{verbatim}
\usepackage{multirow}
\usepackage{arydshln}
\usepackage{cite}
\usepackage{float}
\usepackage{booktabs}
\usepackage{graphicx}
\usepackage[margin=1cm]{caption}
\usepackage{hyperref}

\usepackage{eso-pic}

\hypersetup{colorlinks=true,linkcolor=blue,citecolor=blue,urlcolor=blue}
\usepackage{nicematrix}
\NiceMatrixOptions{custom-line = {letter=I, color=black!30}}
\usepackage{tikz}
\usetikzlibrary{patterns.meta}

\def\CC{{\cal C}}

\def\i{\iota}

\usepackage{xcolor}
\usepackage{colortbl}
\definecolor{sph}{HTML}{C72921}
\definecolor{bnc}{HTML}{2257A8}
\usepackage{cleveref}
\usepackage{tikz}
\usetikzlibrary{arrows.meta,patterns,decorations.pathmorphing,calc}

\newcommand{\Z}{\mathbb{Z}}
\newcommand{\RP}{\mathbb{RP}}
\newcommand{\cupone}{\cup_{1}}

\theoremstyle{definition}

\title{Infrared TQFT and Boundary Phases of Confining $(SU(4)/\Z_2)_0$ Yang--Mills Theory}
\author{%
Jin Chen$^{a,b}$,
Zhihao Duan$^{c}$,
Qiang Jia$^{d}$,
Sungjay Lee$^{e}$
\\[1em]
\small
\begin{tabular}{c}
$^{a}$Department of Physics, Xiamen University,\\
Xiamen 361005, China\\[0.5em]
$^{b}$Peng Huanwu Center for Fundamental Theory,\\
Hefei, Anhui 230026, China\\[0.5em]
$^{c}$Shanghai Institute for Mathematics and Interdisciplinary Sciences (SIMIS),\\
Shanghai 200433, China\\[0.5em]
$^{d}$Department of Physics,\\
Korea Advanced Institute of Science \& Technology,\\
Daejeon 34141, Korea\\[0.5em]
$^{e}$Korea Institute for Advanced Study,\\
85 Hoegiro, Dongdaemun-Gu, Seoul 02455, Korea
\end{tabular}%
}
\date{}

\begin{document}

\AddToShipoutPictureFG*{\AtTextUpperLeft{%
  \makebox[\textwidth][r]{\begin{tabular}[t]{@{}r@{}}
    USTC-ICTS/PCFT-26-85\\
    KIAS-P26085
  \end{tabular}}}}

\maketitle

\begin{abstract}
\noindent
Pure $SU(4)$ Yang--Mills theory with the $\Z_2$ subgroup of its center gauged has two $\Z_2$
one-form symmetries $\Z_2^e\times\Z_2^m$. The theory is known to exhibit a mixed 't~Hooft anomaly of Bockstein type. Assuming confinement with a mass gap, the anomaly forbids a trivially gapped vacuum. We construct the infrared topological field theory of the confining vacuum. It is a $\Z_2$ gauge theory in which the electric symmetry fractionalizes on the magnetic surface. 
We then study the boundaries of the confining vacuum. The two simplest gapped boundaries each break one of the two symmetries $\Z_2^e\times\Z_2^m$. 
A boundary that preserves both symmetries carries a toric code glued to the bulk.
The toric code boundary can be deformed
continuously into the gapped boundary with the broken magnetic symmetry $\Z_2^m$. 
The transition between the two is described by the Ising$^\ast$ theory. The confining vacuum therefore admits a critical boundary that can be reached by tuning a single parameter.
\end{abstract}

\newpage 

\tableofcontents

\newpage
\numberwithin{equation}{section}

\section{Introduction and Conclusion}
\label{sec:intro}

Pure $SU(N)$ Yang--Mills theory is believed to confine with a mass gap. The genuine line
operators of this theory are the Wilson lines, and those with nonzero $N$-ality obey an
area law. Namely, the electric $\Z_N$ one-form symmetry associated with the center of the
gauge group is unbroken \cite{Gaiotto:2014kfa}. In the conventional picture, the corresponding
vacuum carries no topological order, and the infrared theory is completely trivial. 
In particular, nothing in the infrared requires protected modes on a boundary when the theory is placed in a finite box.

One can gauge a subgroup $\Z_P$ of the center symmetry and obtain a theory with gauge group $SU(N)/\Z_P$. This comes with a choice of discrete theta angle. 
On $\mathbb{R}^{1,3}$, two theories before and after gauging have the same local operators and the same correlation functions. 
In particular, the gauging does not change the confining dynamics. 
The theories nevertheless differ in the spectrum of genuine line operators
and the one-form symmetry acting on them \cite{Aharony:2013hda}. 
These global differences can manifest themselves in the infrared as a
nontrivial topological sector depending on the global structure
of the gauge group and the discrete theta angle \cite{Aharony:2013hda,Gukov:2013zka,Kapustin:2014gua}.

A simple example is $SU(4)$ Yang--Mills theory with the $\Z_2$ subgroup of
its $\Z_4$ center gauged and the discrete theta angle set to zero. 
We denote the theory by $(SU(4)/\Z_2)_0$. Since $SU(4)\simeq Spin(6)$, it is the same as $SO(6)_+$ Yang-Mills theory. 
It has an electric one-form symmetry $\Z_2^{e}$ with a two-form background $E$ and a
magnetic one-form symmetry $\Z_2^{m}$ with a two-form background $F$. 
We assume that the parent $SU(4)$ theory confines with a mass gap and has no topological order. 
In $(SU(4)/\Z_2)_0$ the Wilson line $(2,0)$ then obeys an area law while the 't~Hooft line $(0,2)$ obeys a perimeter law \cite{tHooft:1977nqb}. 
Thus, $\Z_2^e$ symmetry is unbroken while  $\Z_2^m$ is spontaneously broken. 
Moreover, the two symmetries have the mixed 't~Hooft anomaly \cite{Tachikawa:2017gyf,Hsin:2020nts,Duan:2024xbb}
\begin{align}
S_5=i\pi\int_{X_5}F\cup\beta(E)\,,
\label{eq:intro-inflow}
\end{align}
where $X_5$ is a five-manifold whose boundary is the spacetime $M_4$. 
The map $\beta$ is the Bockstein of the extension $0 \to \Z_2\to\Z_4\to\Z_2 \to 0$. 
Here the class of $\beta(E)$ is the obstruction to lifting $E$ to a closed $\Z_4$ background. 
The anomaly thus remembers the $\Z_4$ center of the parent theory. Each symmetry can be gauged by itself, but the two cannot be gauged together.

The confining vacuum of $(SU(4)/\Z_2)_0$ therefore cannot be trivially gapped. 
It has to be described by a topological field theory in the infrared limit that matches the above anomaly \eqref{eq:intro-inflow}. Here we also note that the unbroken electric symmetry should act on the topological sector in a certain way, otherwise \eqref{eq:intro-inflow} cannot be reproduced.  The same kind of anomaly appears in $(SU(PQ)/\Z_P)_0$ whenever $P$ and $Q$ are not coprime \cite{Hsin:2020nts}. 

In the present work, we address two natural questions. 
The first is which the infrared topological theory describes the vacuum, and how the symmetries act on it. The second is what boundaries the confining vacuum can have. 

It was argued in \cite{Hsin:2025ido} that the corresponding vacuum can be described by a 
topological $\Z_2$ gauge theory where the unbroken $\Z_2^e$ fractionalizes. The Bockstein braiding in \cite{Hsin:2026jcs} provides a general framework for this fractionalization.
In order to make this picture explicit, we present an action for the infrared theory with both backgrounds turned on,
\begin{align}
S_A=i\pi\int_{M_4}\Big[\,\delta a\cup b+F\cup b+a\cup\beta(E)\,\Big]\,,
\label{eq:intro-action}
\end{align}
where $a$ and $b$ are dynamical $\Z_2$ cochains of degree one and two, and the BF term describes
a $\Z_2$ gauge theory. We then examine to what extent this infrared action is unique, and compare the statistics of its line operator with that of the ultraviolet 't~Hooft line operator $(0,2)$. 
We also use the explicit infrared theory to study the boundaries of the confining vacuum. The bulk is gapped but not completely trivial. 
It is therefore natural to ask which boundaries it admits and whether a boundary can preserve both symmetries. 

We give a detailed account of each section. 
In Section~\ref{sec:setup} we review the mixed 't Hooft anomaly of our interest. 
In the symmetry topological field theory (SymTFT), it appears as a braiding phase $\pm i$ between the generators of $\Z_2^e$ and $\Z_2^m$. In other words, the electric symmetry acts projectively on the magnetic generator. We also derive the anomaly directly from the Yang-Mills partition function. In Section~\ref{sec:bulk} we construct the infrared theory with action \eqref{eq:intro-action}.
Its Wilson line $W=(-1)^{\oint a}$ is the infrared image of the
't~Hooft line $(0,2)$. The coupling $F\cup b$ gives $W$ unit charge under $\Z_2^{m}$, and
$W$ is neutral under $\Z_2^{e}$. The coupling $a\cup\beta(E)$ describes the fractionalization
of the electric symmetry on the magnetic surface $U=(-1)^{\oint b}$. The action
\eqref{eq:intro-action} reproduces the anomaly \eqref{eq:intro-inflow} as well as the dependence on the $\Z_4$ lift of $E$ found in the ultraviolet partition function. Here the backgrounds $E$ and $F$ remain independent.

In Section~\ref{sec:unique} we ask to what extent the action \eqref{eq:intro-action} is
unique. We keep the field content and the BF term fixed, and restrict to couplings linear in
the dynamical fields. It turns out that anomaly matching, together with the charges and the
bosonic statistics of $W$, leaves two possible models. They differ by stacking with an invertible
phase of the background fields $E$ and $F$. In this sense $S_A$ is unique up to invertible stacking. In Section~\ref{sec:lines} we compute the spin of $W$ and confirm that it is a boson, which agrees with the 't~Hooft line in the ultraviolet. On non-spin manifolds, the comparison distinguishes further assignments of line statistics \cite{Ang:2019txy}. A variant with a fermionic magnetic line corresponds to a gravitational deformation of \eqref{eq:intro-action}.

Finally, in Section~\ref{sec:boundary} we turn to boundaries of the confining vacuum. We begin
in Section~\ref{sec:bd-forms} with the two simplest gapped boundaries. It turns out that each
of them breaks one of the two symmetries. Namely, the line $W$ can end on the first one, and
the surface $U$ can end on the second one. It is known that a gapped boundary preserving both
symmetries cannot be trivially gapped \cite{Thorngren:2020yht,Hsin:2026jcs}, so such a
boundary needs topological degrees of freedom of its own. We find that a toric code
\cite{Kitaev:1997wr} glued diagonally to the bulk gives such a boundary, which we call the
wall. In Section~\ref{sec:bd-lift} we couple the wall to the electric background. This
coupling needs extra data that cannot be chosen on the wall alone. 
The anomaly inflow picture explains where these extra data come from. 
They live on a membrane in the five-dimensional inflow geometry. 
The wall coupled to $E$ is then a relative theory in the sense of \cite{Freed:2012bs}, defined
together with this membrane.
Then in Section~\ref{sec:bd-interp} we turn the backgrounds off and add a boundary Ising field charged under the bulk $\Z_2$ gauge field. A single hopping coupling interpolates between the wall and the boundary with broken $\Z_2^m$. 
Note that the flip of the Ising spin is a gauge identification. Hence only Ising-even operators are genuine local operators on the boundary. 
The transition lies in the Ising$^*$ universality class \cite{Schuler:2016kuw}, which has a single relevant Ising-even scalar \cite{Kos:2016ysd,Simmons-Duffin:2016wlq}. One thus reaches a
critical boundary by tuning one parameter, while the bulk stays gapped. As a remark, the analysis of those boundaries can be applied to general $\Z_2$ gauge theories.

Several questions remain open, and let us briefly describe a few further
directions. First, within pure Yang--Mills theory, it would be interesting to go
beyond the linear couplings of Section~\ref{sec:unique} and to extend the analysis to
$(SU(PQ)/\Z_P)_0$ with $P$ and $Q$ not coprime, where the same kind of anomaly appears
\cite{Hsin:2020nts}. More generally, our results may be useful for other confining gauge
theories with a mixed anomaly of Bockstein type.

Second, let us consider $\mathcal{N}=1$ super Yang-Mills theory with gauge group $SO(6)_+$.
It has four vacua related by the spontaneously broken $\Z_8$ chiral symmetry. Each vacuum
carries a $\Z_2$ gauge theory \cite{Aharony:2013hda}, and the deconfined line alternates
between $(0,2)$ and $(2,2)$ \cite{Bhardwaj:2021zrt}. Hence the unbroken one-form symmetry is
$\Z_2^e$ in two of the vacua and the diagonal subgroup of $\Z_2^e\times\Z_2^m$ in the other two.
Two vacua with the same unbroken symmetry still differ by an invertible phase of $E$. It would be interesting to determine the theories on the domain walls between these vacua and to understand how they are constrained by the fractionalization in the bulk. For $SU(N)$ the domain wall theories were proposed in \cite{Acharya:2001dz} and tested in \cite{Delmastro:2020dkz}.
The wall between adjacent vacua separates two $\Z_2$ gauge theories with different unbroken
one-form symmetries. A natural starting point is to gauge the $\Z_2$ subgroup of the center in
the coupled system of the $SU(4)$ bulk and wall \cite{Hsin:2018vcg}. One then has to determine
how the bulk lines $(0,2)$ and $(2,2)$ meet at the wall. They differ by the Wilson line $(2,0)$,
so the junction has to carry the charge of this line. Similar questions arise for the
interfaces of adjoint QCD across which the fermion mass changes sign \cite{Hsin:2025ido}.
They also arise for the CP domain wall of $SO(6)_+$ Yang--Mills theory at $\theta=\pi$ if CP
is spontaneously broken \cite{Gaiotto:2017yup}.

The Ising$^*$ transition of Section~\ref{sec:bd-interp} was found with the backgrounds turned
off. It would be interesting to couple the critical boundary to $E$ and $F$ and to determine
how its defect correlators transform when the membrane of Section~\ref{sec:bd-lift} is changed.

Our infrared action was obtained under the assumption that the parent $SU(4)$ vacuum is
trivially gapped. A derivation in a controlled setting would be desirable. In the confining
vacua of $\mathcal{N}=2$ super Yang--Mills theory softly broken to $\mathcal{N}=1$ the
confinement is driven by the condensation of mutually local dyons
\cite{Seiberg:1994rs,Douglas:1995nw}. Comparing the condensate with the lattice of genuine
lines identifies the surviving $\Z_2$ gauge theory \cite{Aharony:2013hda}.
It would be instructive to derive the coupling
$a\cup\beta(E)$ from the microscopic description in these settings.
We hope to return to some of these problems in the near future.

\section{Pure Yang-Mills Theory with Mixed 't Hooft Anomaly}
\label{sec:setup}

Here we present the mixed 't Hooft anomaly between one-form symmetries of the pure Yang-Mills theory of our interest. 
The anomaly appears as a braiding phase in the SymTFT, as two signs in the Yang--Mills partition function, and as a five-dimensional inflow built from a Bockstein \cite{Hsin:2020nts,Tachikawa:2017gyf,Ang:2019txy,Duan:2024xbb}.

\subsection{Lines and their braiding}
\label{sec:setup-lines}

We can label genuine lines of a gauge theory with $su(4)$ algebra by charges
$(e,m)\in\Z_4\times\Z_4$ with Dirac pairing
\begin{align}
\big\langle(e,m),(e',m')\big\rangle=\frac{em'-e'm}{4}\,.
\label{eq:pairing}
\end{align}
The pairing must be integral on the lattice of genuine lines \cite{Aharony:2013hda}.
Gauging $\Z_2\subset\Z_4$ gives two variants. The lattice
$L_0=\{(0,0),(2,0),(0,2),(2,2)\}$ has the one-form symmetry $\Z_2^{e}\times\Z_2^{m}$ \cite{Gaiotto:2014kfa},
and the lattice $L_1=\langle(1,2)\rangle\simeq\Z_4$ has the one-form symmetry $\Z_4$.
In the present work, we focus on the pure Yang-Mills theory $(SU(4)/\Z_2)_0$ with $L_0$. The electric factor $\Z_2^{e}$ acts on the Wilson line
$(2,0)$ and couples to a background $E\in Z^2(M_4,\Z_2)$. The magnetic factor
$\Z_2^{m}$ acts on the 't~Hooft line $(0,2)$ and couples to a background
$F\in Z^2(M_4,\Z_2)$.

Let us see the anomaly first in the symmetry topological field theory (SymTFT) \cite{Apruzzi:2021nmk,Freed:2022qnc,Kaidi:2022cpf,Kaidi:2023maf}. A four-dimensional theory with a $\Z_4$ one-form symmetry can be placed on a boundary of a five-dimensional $\Z_4$ BF theory \cite{Witten:1998wy,Kaidi:2022cpf}.
The surface operators of this bulk theory are labeled by $(a,b)\in\Z_4\times\Z_4$, and
two surfaces link with the phase
\begin{align}
\big\langle(a,b),(a',b')\big\rangle_{\rm braid}
=\exp\Big[\frac{2\pi i}{4}\big(ab'-a'b\big)\Big]\,.
\label{eq:setup-braid}
\end{align}
A gapped boundary is a choice of the surfaces that can end on it. The surfaces in
$L_0$ end on the boundary, and their ends are the genuine lines. The other surfaces
cannot end, and on the boundary they act as symmetry operators. Two surfaces that
differ by an element of $L_0$ give the same symmetry operator. The symmetry is
therefore the quotient $(\Z_4\times\Z_4)/L_0=\Z_2^e\times\Z_2^m$.

The generators of $\Z_2^e\times\Z_2^m$ are the classes $U_e=[(0,1)]$ and $U_m=[(1,0)]$. Their mutual braiding is nontrivial. For instance, 
\begin{align}
    \big\langle(1,0),(0,1)\big\rangle_{\rm braid}&=e^{2\pi i/4}=i\,.
\end{align}
Note that the above braiding phase is defined only up to sign. 
For instance, 
\begin{align}
    \big\langle(3,0),(0,1)\big\rangle_{\rm braid}&=-i\ ,
\end{align}
where $(3,0)$ and $(1,0)$ are in the same class $U_m$. 
The square of the braiding phase nevertheless has no ambiguity,   
\begin{align}
\begin{split}
    \big\langle(1,0),(0,1)\big\rangle_{\rm braid}^{2}
    &=\big\langle(1,0),(0,2)\big\rangle_{\rm braid}=-1\,.
    \\
    \big\langle(3,0),(0,1)\big\rangle_{\rm braid}^{2}
    &=\big\langle(3,0),(0,2)\big\rangle_{\rm braid}=-1\,.
\end{split}
\label{eq:braidi}
\end{align}
It implies that 't~Hooft line $(0,2)$ carries $\Z_2^{m}$ charge one, independently of choice of representatives. \eqref{eq:braidi} also describes the projective action of  $U_e$ on $U_m$. Acting $\Z_2^{e}$ on $U_m$ twice gives $-1$, although $\Z_2^{e}$ squares to the identity on every genuine line \cite{Hsin:2026jcs}. This projective action is reflected in the symmetry fractionalization of the infrared theory, as will be discussed in Section~\ref{sec:ir-action}.

Both generators square into the condensed lattice, $U_e^{2}=[(0,2)]$ and
$U_m^{2}=[(2,0)]$. Both generators have order two, and the symmetry group is $\Z_2^e\times\Z_2^m$. Their mutual braiding is however a fourth root of unity. 
An ordinary product of two $\Z_2$ backgrounds can only produce the braiding $-1$. 
The phase $\pm i$ remembers that $\Z_2^{e}$ sits inside the $\Z_4$ center via the extension $0\to\Z_2\to\Z_4\to\Z_2\to0$. 
As we will see shortly, this extension is encoded in the 't Hooft anomaly by a Bockstein. Note also that the self-braidings of both generators vanish. 
Each symmetry by itself is anomaly free, and the anomaly should be purely mixed. 
In Section~\ref{sec:setup-ym} we recover this anomalous phase from the partition function, and provide in Section~\ref{sec:ir-anomaly} a five-dimensional inflow.

\subsection{The anomaly from the partition function}
\label{sec:setup-ym}

Here we derive the mixed anomaly directly from the Yang--Mills theory. The derivation also demonstrate why the electric background should come with an integral lift.

Let us begin with $SU(4)$ Yang--Mills theory. Its one-form global symmetry is the center $\Z_4$, and a background for it is a $\Z_4$ two-cochain $B_4$ on a closed oriented four-manifold $M_4$. The background has to be closed,
\begin{align}
\delta B_4=0 \pmod 4\,.
\label{eq:setup-B4}
\end{align}
On a lattice, $B_4$ is a center flux through each plaquette, and $\delta B_4$ is the net flux that leaves each cube. A nonzero value would mean that a symmetry surface ends inside the cube. The pure Yang-Mills theory has nothing on which such a surface could end. We write $Z_{SU(4)}[B_4]$ for the partition function with a closed background.

The theory $(SU(4)/\Z_2)_0$ is $SU(4)$ Yang--Mills theory with the subgroup $\Z_2$ of the $\Z_4$ center symmetry gauged \cite{Kapustin:2014gua}. As described in \cite{Duan:2024xbb}, its partition function can expressed as follows, 
\begin{align}
Z_{\rm UV}[\widetilde E,F]=\sum_{b}Z_{SU(4)}\big[\widetilde E+2b\big]\,(-1)^{\int_{M_4} F\cup b}\,.
\label{eq:uv-Z}
\end{align}
Here we first split the background as $B_4=\widetilde E+2b$. To gauge $\Z_2$, $b$ 
is promoted to be dynamical. One can also argue that $E=B_4 \bmod 2$ is the background two-form gauge field with respect to the electric symmetry $\Z_2^{e}$. 
The background $\widetilde E$ can be understood as a $\Z_4$ lift of $E$. 
Since $\delta E=0 \bmod 2$, the coboundary of $\widetilde{E}$ becomes even and its half then defines the Bockstein\footnote{On a tetrahedron $[v_0v_1v_2v_3]$, let $E$ equal one on
the faces $[v_1v_2v_3]$ and $[v_0v_1v_3]$ and zero on the other two. With the lift of values $0$
and $1$ one finds $\delta\widetilde E=1-0+1-0=2$ and $\beta(E)=1$. If instead $E$ equals one on
$[v_1v_2v_3]$ and $[v_0v_2v_3]$, then $\delta\widetilde E=1-1=0$ and $\beta(E)=0$. Both choices have
vanishing mod-two coboundary on this simplex.}
\begin{align}
\beta(E)=\tfrac12\,\delta\widetilde E \bmod 2\,.
\label{eq:setup-bock}
\end{align}
The condition \eqref{eq:setup-B4} on $\widetilde E+2b$ then reads
\begin{align}
\delta b=\beta(E) \bmod 2\,.
\label{eq:uv-bconstraint}
\end{align}
Notice that the sum in \eqref{eq:uv-Z} runs over the $\Z_2$ two-cochains $b$ that obey \eqref{eq:uv-bconstraint}. When the class of $\beta(E)$ does not vanish there is no such $b$, and the partition function vanishes.  On the other hand, $F$ is the background gauge field of the magnetic symmetry $\Z_2^{m}$ emergent after the gauging. It couples to the dynamical gauge field $b$. 

Let us now ask how $Z_{\rm UV}$ depends on the background gauge fields $E$ and $F$. 
We begin with the electric gauge transformation $E\to E+\delta\mu$ with
$\mu\in C^1(M,\Z_2)$. Under the transformation, the lift has to transform as well,
\begin{align}
\widetilde E\to\widetilde E+\delta\widetilde\mu+\iota(\lambda)\,,\qquad \lambda\in C^2(M,\Z_2)\,,
\label{eq:uv-Egauge}
\end{align}
where $\iota:\mathbb Z_2\hookrightarrow\mathbb Z_4$ sends $1$ to $2$, and we will simply write $2\lambda$ for $\iota(\lambda)$ from now on. The two pieces act differently on $B_4=\widetilde E+2b$. 
$\delta\widetilde\mu$ shifts $B_4$ by an exact $\Z_4$ cochain, which is nothing but an ordinary $\Z_4$ gauge transformation. Since the center symmetry of the $SU(4)$ pure Yang-Mills theory has no anomaly of its own, $Z_{SU(4)}[B_4]$ is invariant under it. The electric gauge transformation therefore acts on $Z_{\rm UV}$ only through $2\lambda$. One can then show that 
\begin{align}
\begin{split}
Z_{\rm UV}[\widetilde E+2\lambda,F]&=\sum_{b}Z_{SU(4)}\big[\widetilde E+2b+2\lambda \big]\,(-1)^{\int_{M_4} F\cup b}\,, 
\\
&= (-1)^{\int_{M_4} F\cup \lambda} Z_{\rm UV}[\widetilde E,F]\,,
\end{split}
\label{eq:uv-anomE}
\end{align}
where we used for the last equality the fact that $B_4=\widetilde E+2b$ remains the same if we shift the summation variable $b\to b+\lambda$.

We next turn to the magnetic background. Under a gauge transformation $F\to F+\delta\nu$ with $\nu\in C^1(M,\Z_2)$, one finds 
\begin{align}
\begin{split}
Z_{\rm UV}[\widetilde E,F+\delta \nu]&=\sum_{b}Z_{SU(4)}\big[\widetilde E+2b\big]\,(-1)^{\int_{M_4} (F+\delta\nu) \cup b} \,, 
\\
&= (-1)^{\int_{M_4} \nu \cup \beta(E)} Z_{\rm UV}[\widetilde E,F]\,,
\end{split}
\label{eq:uv-anomF}
\end{align}
where we used for the last equality the relation \eqref{eq:uv-bconstraint}, i.e., $\int_M\delta\nu\cup b=\int_M\nu\cup\beta(E)$. 

Note that each of signs in \eqref{eq:uv-anomE} and \eqref{eq:uv-anomF} involves both backgrounds. The sign in \eqref{eq:uv-anomE} becomes trivial with $F=0$ while the second is trivial with $E=0$ and $\widetilde E=0$. The phases appear only when both backgrounds are switched on. What the phases obstruct is gauging the $\Z_2^e$ and $\Z_2^m$ together, {\it a.k.a.} the mixed 't Hooft anomaly between them.


\subsection{The Bockstein inflow}
\label{sec:ir-anomaly}

As mentioned in Section~\ref{sec:setup-lines}, the generators of $\Z_2^{e}$
and $\Z_2^{m}$ square to condensed lines. They however braid with the phase $\pm i$ \eqref{eq:braidi}. A phase of order four between two symmetries of order two cannot arise from an ordinary product of two $\Z_2$ classes alone. 
It thus requires a $\Z_4$ lift of one of them, as demonstrated in \cite{Duan:2024xbb}. In Section~\ref{sec:setup-ym}, the electric background $E$ is defined only together with its lift $\widetilde E$, and changing $\widetilde E$ by $2\lambda$ multiplies the partition function by the sign \eqref{eq:uv-anomE} that depends on the magnetic background. 

A dependence on the lift is exactly what a Bockstein measures. Under
$\widetilde E\to\widetilde E+2\lambda$ the cochain $\beta(E)$ of \eqref{eq:setup-bock} shifts by $\delta\lambda$, while $E$ and the class of $\beta(E)$ are left invariant. The two anomalous phases can be understood through the anomaly inflow mechanism. The five-dimensional action of our interest takes the following form, 
\begin{align}
S_5=i\pi\int_{X_5}F\cup\beta(E)\,.
\label{eq:ir-inflow}
\end{align}
Here $X_5$ is a five-manifold with $\partial X_5=M_4$ over which the backgrounds and the lift extend. The sign $(-1)^{\int F\cup\beta(E)}$ is the fourth root of unity of
Section~\ref{sec:setup-lines} in disguise. Reading $F$ with the values $0$ and $1$,
one has
\begin{align}
(-1)^{\int_{X_5}F\cup\beta(E)}
=\exp\Big[\frac{\pi i}{2}\int_{X_5}F\cup\delta\widetilde E\Big]\,.
\label{eq:setup-order4}
\end{align}
The order-four braiding is now written as a local density of $\Z_2$ backgrounds at the price of the lift. The dependence on the lift is only a boundary term. Since
$\delta F=0$ and $\delta\beta(E)=0$, one finds 
\begin{align}
\begin{split}
\Delta_\lambda S_5&=i\pi\int_{X_5}F\cup\delta\lambda=i\pi\int_{M_4}F\cup\lambda\,,
\\
\Delta_\nu S_5&=i\pi\int_{X_5}\delta\nu\cup\beta(E)=i\pi\int_{M_4}\nu\cup\beta(E)\,.
\end{split}
\label{eq:ir-lift}
\end{align}
The former is the variation under a shift of the lift while the latter is the
variation under the magnetic gauge transformation $F\to F+\delta\nu$. 
They are exactly the signs in \eqref{eq:uv-anomE} and \eqref{eq:uv-anomF}. 
The infrared theory of the pure $(SU(4)/\Z_2)_0$ Yang-Mills theory has to reproduce the same transformation rules. 

For general $(SU(PQ)/\Z_P)_0$ the same computation gives the anomaly
\begin{align}
S_5=\frac{2\pi i}{P}\int_{X_5}F\cup\beta_Q(E)\,,
\label{eq:setup-PQ}
\end{align}
where $\beta_Q$ is the Bockstein of $0\to\Z_P\to\Z_{PQ}\to\Z_Q\to0$, in agreement with
\cite{Hsin:2020nts}.

\subsection{An example on $\RP^3\times S^1$}
\label{sec:setup-example}

Let us illustrate the constraint \eqref{eq:uv-bconstraint} on $M_4=\RP^3\times S^1$, where the
Bockstein does not vanish in cohomology. Let $u$ be the generator of
$H^1(\RP^3,\Z_2)$ and $v$ that of $H^1(S^1,\Z_2)$. The cohomology ring is then given by
\begin{align}
H^*(M_4,\Z_2)=\Z_2[u,v]/(u^4,v^2)\,,\qquad \int_{M_4}u^3\cup v=1\,,
\label{eq:ex-ring}
\end{align}
where powers denote cup products. 
In degree two, it is spanned by $u^2$ and $u\cup v$
\begin{align}
    H^2(M_4,\mathbb{Z}_2)=\mathbb{Z}_2\langle u^2\rangle \oplus \mathbb{Z}_2 \langle uv\rangle\,. 
\end{align}
The Bockstein acts as
\begin{align}
\begin{split}
\beta(u)&=u^2\,,\qquad \beta(v)=0\,,
\\
\beta(u^2)&=0\,,\qquad \beta(u\cup v)=u^2\cup v\,.
\end{split}
\label{eq:ex-bock}
\end{align}
The first line concerns the generators. 
The relation $\beta(u)=u^2$ holds on $\RP^3$, and $\beta(v)=0$ since $v$ lifts to an integral class. 
The second line follows from the Leibniz rule $\beta(x\cup y)=\beta(x)\cup y+x\cup\beta(y)$. 

Let us express the class of the electric background as $[E]=p\,u^2+q\,u\cup v$ with $p,q\in\Z_2$. Then, one can show that
\begin{align}
[\beta(E)]=q\,u^2\cup v\,.
\label{eq:ex-betaE}
\end{align}
For $q\neq0$ the class does not vanish. No $b$ obeys \eqref{eq:uv-bconstraint}, and
$Z_{\rm UV}[\widetilde E,F]=0$ for every $F$.

The same condition can be seen from the holonomies. 
Let $\mathcal C_\tau$ be the torsion one-cycle of $\RP^3$, and let $g_1,g_2\in SU(4)$ be the holonomies along $\mathcal C_\tau$ and along $S^1$. 
Given the background $B_4$, the holonomies obey
\begin{align}
\begin{split}
g_1g_2g_1^{-1}g_2^{-1}&=\exp\Big(\frac{2\pi i}{4}\int_{\Sigma_1}B_4\Big)\,,
\\
g_1^2&=\exp\Big(\frac{2\pi i}{4}\int_{\Sigma_2}B_4\Big)\,.
\end{split}
\label{eq:ex-hol}
\end{align}
where the two surfaces are
\begin{align}
\Sigma_1=\mathcal C_\tau\times S^1\,,\qquad \partial\Sigma_2=2\,\mathcal C_\tau\,.
\end{align}
Since the commutator is central, the commutator of $g_1^2$ with $g_2$ is
\begin{align}
   g_1^2 g_2 = g_2 g_1^2  \exp\Big(\frac{2\pi i}{2}\int_{\Sigma_1}B_4\Big)\ .
\end{align}
At the same time, $g_1^2$ is itself central and must commute with $g_2$.
Hence $\int_{\Sigma_1} B_4=0 \bmod 2$. Since $B_4=E \bmod 2$, this integral is the same as $\int_{\Sigma_1}E$. Since the class $u\cup v$ gives one and $u^2$ gives
zero on $\Sigma_1$, one finally obtains the condition $q=0$.

\section{The Infrared Topological Field Theory}
\label{sec:bulk}

The pure $SU(4)$ Yang--Mills theory is expected to confine with a mass gap and a trivially gapped vacuum. Gauging the $\Z_2$ subgroup of its center one-form symmetry does not affect the local dynamics. It only changes the spectrum of genuine lines and the sum over topological sectors. We therefore expect $(SU(4)/\Z_2)_0$ to confine with a mass gap as well. The mixed anomaly of Section~\ref{sec:ir-anomaly} nevertheless forbids its vacuum from being trivially gapped. In the infrared limit, the gauge theory should be described by a topological field theory with the same anomaly. We construct in this section the infrared theory of the confining vacuum and its coupling to the backgrounds $E$ and $F$.

\subsection{Infrared degrees of freedom}
\label{sec:ir-matching}

We first examine where the fields of the infrared topological field theory arise from and how the anomaly constrains their coupling to the background $\Z_2$ gauge fields. 

We note that the magnetic sector of the four-dimensional Yang-Mills theory 
survives at long distance \cite{Gukov:2013zka}. This is because the 't~Hooft line $(0,2)$ obeys a perimeter law \cite{Gaiotto:2014kfa} and appears in the infrared as a genuine line. We denote it by $W$. The magnetic symmetry $\Z_2^{m}$ acts on $W$ and is
spontaneously broken, and its generating surface $U$ survives as well.
The surface $U$ can be understood as the infrared image of the generator $U_m$ of Section~\ref{sec:setup-lines}. $W$ carries $\Z_2^{m}$ charge one because $U_m$ braids with the 't~Hooft line by $-1$.
On the other hand, the Wilson line $(2,0)$ obeys an area law, so it cannot appear as a genuine line of the infrared theory. The unbroken electric symmetry $\Z_2^{e}$ therefore has no field of its own at long distance. It can act only through its background $E$, and we will see in the next subsection that it acts on the surface sector by symmetry fractionalization.

The deconfined line is a $\Z_2$ line, since two copies of it fuse to the trivial line. The minimal topological theory with such a line together with a surface is the $\Z_2$ gauge theory. In cochain variables, the theory reads \cite{Kapustin:2014gua} 
\begin{align}
S_0 &= i\pi\int_{M_4} \delta a\cup b\,,
\label{eq:ir-BF}
\end{align}
where $a$ is a $\Z_2$ one-cochain and $b$ a $\Z_2$ two-cochain on a triangulation of a closed oriented four-manifold $M_4$ that may be non-spin. 
In fact, a precise definition of \eqref{eq:ir-BF} uses the lattice together with its dual lattice, as in \cite{Kapustin:2013qsa}. We return to this point in Section~\ref{sec:bd-interp}.

We take \eqref{eq:ir-BF} as our infrared order. One can then identify the above line operator $W$ and surface operator $U$ as 
\begin{align}
\begin{split}
W(\gamma) &= (-1)^{\int_\gamma a}\,,
\\
U(\Sigma) &= (-1)^{\int_\Sigma b}\,,
\end{split}
\label{eq:ir-op}
\end{align}
and $U$ links $W$ with the sign $-1$.
The fields $a$ and $b$ are thus topological variables that describe the long-distance sectors of the magnetic side.

What remains is the coupling of this theory to $E$ and $F$. Under a background gauge transformation, the partition function must pick up the boundary variation of \eqref{eq:ir-inflow} with no pure-$E$, pure-$F$ or gravitational phase. We look for the coupling among local cochain terms of degree four built from $a$, $b$, $E$, $F$ and $w_2$. Here we include the second Stiefel-Whitney class $w_2$ because $M_4$ may be non-spin.

\subsection{Minimal theory and its anomaly matching}
\label{sec:ir-action}

Here we present the minimal action and verify that it has exactly the same mixed anomaly \eqref{eq:ir-inflow}. The action $S_A$ of the minimal theory becomes
\begin{align}
S_A\;=\;i\pi\int_{M_4}\Big[\,\delta a\cup b\;+\;F\cup b\;+\;a\cup\beta(E)\,\Big]\,.
\label{eq:Smin}
\end{align}
Here, the first term is the $\Z_2$ gauge theory \eqref{eq:ir-BF}, the
second gives $W$ unit charge under $\Z_2^{m}$, and the third lets $\Z_2^{e}$ act on the surface sector $U$. To see this, let us vary $a$ and $b$ to obtain 
\begin{align}
\begin{split}
\delta a &= F\,,
\\
\delta b &= \beta(E)\,.
\end{split}
\label{eq:eom}
\end{align}
Both are consistent with $\delta F=0$ and $\delta\beta(E)=0$. The first equation shows that the magnetic background modifies the flatness for $a$, as expected for a line $W$ with unit $\Z_2^{m}$ charge. The electric background $E$ enters only through the surface which can no longer move freely,
\begin{align}
\frac{U(\Sigma')}{U(\Sigma)} = (-1)^{\int_V\beta(E)}\,,
\quad
\Sigma'-\Sigma = \partial V\,.
\label{eq:frac}
\end{align}
The above equation~\eqref{eq:frac} describes how $\Z_2^{e}$ acts on the magnetic surface via the so-called symmetry fractionalization~\cite{Essin:2013rca,Barkeshli:2014cna}. 
The familiar examples are zero-form symmetries acting projectively on anyons or line operators
\cite{Delmastro:2022pfo,Brennan:2022tyl}. Here a one-form symmetry acts on a surface.
More precisely, it is the infrared picture of the projective action found in
Section~\ref{sec:setup-lines}, where the generator of the broken magnetic symmetry
braids with the electric generator by the order-four phase \eqref{eq:braidi}.
This is the only way the electric symmetry can act at long distance.

The same fractionalization was studied recently in \cite{Hsin:2025ido,Hsin:2026jcs}.
It was argued there that the $SU(4)/\Z_2$ theory flows to a two-form $\Z_2$ gauge theory, and that the generator of the broken magnetic symmetry then carries a fractional charge under the unbroken electric symmetry. The model \eqref{eq:Smin} is an explicit realization of this mechanism.

\eqref{eq:eom} admit a solution only if both $F$ and $\beta(E)$ are trivial in cohomology. Otherwise the partition function of \eqref{eq:Smin} vanishes, $Z_A=0$. 
We can argue that the same conditions emerge in the Yang-Mills theory. 
Since there is no $b$ satisfying  \eqref{eq:uv-bconstraint} for $[\beta(E)]\neq0$, $Z_{\rm UV}[\widetilde E,F]$ \eqref{eq:uv-Z} vanishes identically. 
On the other hand, the partition function $Z_{\rm UV}[\widetilde E,F]$ vanishes dynamically, when the class of $F$ is nontrivial. 
Since the $SU(4)$ vacuum is trivially gapped, we expect $Z_{SU(4)}[B_4]$ of \eqref{eq:uv-Z} to become independent of $b$ at long distances. 
In this infrared limit, $Z_{\rm UV}[\widetilde E,F]$ is proportional to the sum of phases $(-1)^{\int_{M_4}F\cup b}$, which cancel upon summation over $b$. 
We can thus understand the constraint $\delta a=F$ in \eqref{eq:eom} as an infrared manifestation of the vanishing $Z_{\rm UV}[\widetilde E,F]$ for $[F]\neq 0$. 

Under the dynamical gauge transformations $a\to a+\delta\alpha$ and
$b\to b+\delta\Lambda$, the action \eqref{eq:Smin} changes by a coboundary, so it is
invariant on closed $M_4$. 
Under $a\to a+\delta\alpha$, the Lagrangian density shifts by
$\delta\big(\alpha\cup\beta(E)\big)$, while under $b\to b+\delta\Lambda$ it shifts by
$\delta\big((\delta a+F)\cup\Lambda\big)$.

Let us now check the mixed 't~Hooft anomaly. 
We first notice that the action $S_A$ sees $E$ only through $\beta(E)$.
At the level of cochains, $\beta(E)$ depends on the choice of lift $\widetilde E$ introduced in \eqref{eq:setup-bock}.
Note that a gauge transformation $\widetilde E\to\widetilde E+\delta\widetilde\mu$ leaves $\beta(E)$ invariant. On the other hand, the choice of lift $\widetilde E$ is not unique. A change of lift $\widetilde E\to\widetilde E+2\lambda$ where $\lambda\in C^2(M_4,\mathbb Z_2)$ leaves $E$ unchanged but shifts the cochain representative of $\beta(E)$ by the exact term $\delta\lambda$.
We will show that, under this transformation, the partition function
\begin{align}
    Z_A[\widetilde E,F]
    = \sum_{a,b}\exp\!\Big[S_A[a,b,\widetilde{E},F]\Big]
\end{align}
acquires precisely the phase that accounts for the mixed anomaly.

Under $\widetilde E\to\widetilde E+2\lambda$, the action transforms as 
\begin{align}
    S_A[a,b;\widetilde E+2\lambda,F]=S_A[a,b;\widetilde E,F]+i\pi\int_{M_4} a\cup\delta\lambda\,.
\label{eq:ir-liftvar}
\end{align}
The extra term depends on the dynamical field $a$. It is therefore not yet a phase of the backgrounds alone. However, one can show that 
\begin{align}
\begin{split}
    Z_A[\widetilde E+2\lambda,F] & = \sum_{a,b}\exp\!\left[S_A[a,b,\widetilde E,F]+i\pi\int_{M_4} a\cup \delta \lambda\right] ,\ \\
    & = \sum_{a,b} \exp\!\left[S_A[a,b+\lambda,\widetilde E,F]+i\pi\int_{M_4} F\cup \lambda\right]\ , \\
    &=   \sum_{a,b'} \exp\!\left[S_A[a,b',\widetilde E,F]+i\pi\int_{M_4} F\cup \lambda\right]\ ,
\end{split} 
\end{align}
where we used for the last equality the field redefinition $b'=b+\lambda$. Thus the partition function eventually changes by a phase factor depending on the background only,
\begin{align}
Z_A[\widetilde E+2\lambda,F] = (-1)^{\int_{M_4} F\cup \lambda} \;Z_A[\widetilde E,F]\ .
\label{eq:ir-anomE}
\end{align}

The magnetic transformation of $S_A$ also matches in a similar manner. 
Under $F\to F+\delta\nu$ followed by $a\to a+\nu$, one can show 
\begin{align}
S_A[a+\nu,b;\widetilde E,F+\delta\nu]=S_A[a,b;\widetilde E,F]
+i\pi\int_{M_4}\nu\cup\beta(E)\,.
\end{align}
Since $a\to a+\nu$ is a field redefinition, we find
\begin{align}
Z_A[\widetilde E,F+\delta\nu]=(-1)^{\int_{M_4}\nu\cup\beta(E)}\,Z_A[\widetilde E,F]\,.
\label{eq:ir-anomF}
\end{align}

The phases \eqref{eq:ir-anomE} and \eqref{eq:ir-anomF} are exactly the ultraviolet
phases \eqref{eq:uv-anomE} and \eqref{eq:uv-anomF}. Furthermore, by \eqref{eq:ir-lift}, they are the boundary values of the inflow action. 
The product $Z_A\,e^{-S_5}$ is therefore invariant, as for $Z_{\rm UV}$ in Section~\ref{sec:ir-anomaly}.

We verify that $S_A$ matches the mixed 't~Hooft anomaly, and it appears to be the simplest action that does. Whether it is unique is the question we address in the next section.

\section{On the Uniqueness of the Infrared Theory}
\label{sec:unique}

In this section, we argue that $S_A$ is unique up to stacking with an invertible phase within the class of actions defined below. More precisely, any action in this class that reproduces the anomaly \eqref{eq:ir-inflow} and whose deconfined line carries the same charges as the ultraviolet line $(0,2)$ defines a theory equivalent to that of $S_A$ in the absence of background fields. In the presence of backgrounds, its partition function differs from that of $S_A$ at most by an invertible phase of the background fields alone.

Section~\ref{sec:un-equiv} specifies the notion of equivalence and the assumptions underlying the analysis. Section~\ref{sec:un-linear} analyzes the linear class. The anomaly matching admits four solutions, of which two are excluded by the charge assignment of $W$. Section~\ref{sec:un-B} constructs the invertible factor relating the remaining two solutions. Section~\ref{sec:un-nonlin} summarizes our preliminary analysis beyond the linear class and leaves the general nonlinear analysis for future work.

\subsection{Equivalence up to invertible stacking}
\label{sec:un-equiv}

We first specify the notion of equivalence and the data held fixed in the uniqueness statement. Actions that differ by local counterterms involving only the background fields are regarded as equivalent. Such counterterms leave the anomaly class and the correlation functions of dynamical operators invariant. They only change the partition function by an invertible background-dependent phase. 
Examples include the phases $\exp\big(\tfrac{i\pi p}{2}\int_M P(E)\big)$ with $p\in\Z_4$, and their analogous with $F$. Here $P\colon H^2(M,\Z_2)\to H^4(M,\Z_4)$
is the Pontryagin square whose reduction modulo two is the cup square.

We also allow a second type of invertible factor, defined through a five-dimensional extension of the spacetime and background data. It relates the partition functions of two equivalent theories by
\begin{align}
    Z'[M_4;E,F,w_2]
    = T_D[M_4;E,F,w_2]\,Z[M_4;E,F,w_2]\,,
\end{align}
where
\begin{align}
\begin{split}
T_D[M_4;E,F,w_2]
&= \exp\Big(i\pi\int_{X_5}
D(\widetilde E,\widetilde F,\widetilde w_2)\Big)\,,
\\
\partial X_5 &= M_4\,.
\end{split}
\label{eq:un-TD}
\end{align}
Here $D$ is a natural five-cochain density in the background data, and the tildes denote extensions over $X_5$. We require
\begin{align}
    \int_{Y_5}D = 0 \pmod{2}
\label{eq:un-D0}
\end{align}
on every closed oriented five-manifold $Y_5$ equipped with the corresponding background data. Whenever an extension exists, this condition makes $T_D$ independent of its choice. Two extensions glued along $M_4$ with opposite orientations form a closed five-manifold, on which the integral of $D$ vanishes. For the two cases below, \eqref{eq:un-D0} follows from the Wu formula.

On a non-bounding $(M_4;E,F)$ such as $\mathbb{CP}^2$, we can choose a representative $(M_4^0;E^0,F^0)$ of its bordism class as in \cite{Witten:2016cio,Witten:2019bou} and define
\begin{align}
T_D[M_4;E,F,w_2]
= T_D[M_4^0;E^0,F^0,w_2^0]
\times\exp\Big(i\pi\int_{X_5}
D(\widetilde E,\widetilde F,\widetilde w_2)\Big)\,,
\label{eq:un-TD-rel}
\end{align}
where $\partial X_5 = M_4\cup(-M_4^0)$. This is again independent of $X_5$. 
The only freedom left is the value of $T_D$ on the representatives. A different choice
multiplies $T_D$ by a local background counterterm. We include such a factor in our notion of equivalence.

Such a factor \eqref{eq:un-TD} leaves the anomaly intact and does not affect the correlators when the backgrounds are switched off. As we show momentarily, no local counterterm on $M_4$ can reproduce \eqref{eq:un-TD}. 
We nevertheless include stacking with $T_D$ in our notion of equivalence. As with ordinary counterterms, this identifies theories that differ only by an invertible background-dependent factor. It reflects the freedom in specifying a theory relative to a fixed anomaly inflow \cite{Freed:2012bs,Freed:2016rqq}.

We call this relation ``equivalence up to invertible stacking.'' It is generated by natural local redefinitions of $a$ and $b$, natural local background counterterms, operator redefinitions preserving the identification of $W$, and stacking with $T_D$ \eqref{eq:un-TD}. The allowed operator redefinitions include relabeling of genuine operators and local dressing of the magnetic surface. 

Our result establishes uniqueness of the symmetry enrichment modulo invertible phases. It therefore identifies phases that classifications of symmetry-enriched theories may distinguish \cite{Barkeshli:2014cna,Hsin:2019fhf}. These distinctions may become observable upon gauging one of the one-form symmetries. Exploring this possibility lies beyond the scope of the present work.

\noindent\textbf{Two requirements}\ 
The actions we compare with $S_A$ must satisfy two conditions.

\emph{Anomaly matching}
The total 't~Hooft anomaly is exactly the class represented by $\pi\int F\cup\beta(E)$. This class should be in the group of anomalies of 
bosonic theories with the one-form symmetry $\Z_2^{e}\times\Z_2^{m}$ on oriented manifolds. Each background gauge transformation has to preserve \eqref{eq:eom} up to a shift of dynamical fields. It must also give rise to a phase depending only on the backgrounds and gauge parameters. 

\emph{Line matching}
The line $W$ is identified with the ultraviolet line $(0,2)$. It has charge one under $\Z_2^{m}$, is neutral under $\Z_2^{e}$, and has bosonic statistics. No additional condition is imposed on the magnetic surface. As shown in Section~\ref{sec:un-B}, two solutions have identical line data but distinct surface sectors. In other words, the line data alone can not determine the surface sector.

\subsection{The linear analysis}
\label{sec:un-linear}

We begin with the linear class, in which the BF kinetic term is fixed and the remaining couplings are linear in $a$ and $b$:
\begin{align}
    S &= i\pi\int_{M_4} \Big[\,\delta a\cup b+G\cup b+a\cup K\,\Big]+S_{\rm ct}\,,
\end{align}
where
\begin{align}
\begin{split}
G &= F+\epsilon\,E+\rho\,w_2\,,
\\
K &= \sigma_E\,\beta(E)+\sigma_F\,\beta(F)+\sigma_w\,\beta(w_2)\,.
\end{split}
\label{eq:un-linclass}
\end{align}
Here $G$ and $K$ are closed natural cochains of degrees two and three, respectively, built from $E$, $F$, and $w_2$. $S_{\rm ct}$ is a local background counterterm. By natural, we mean cochain expressions built from cup products, cup-$i$ products, and Bocksteins, evaluated by the same rule on every simplex. See \cite{Kapustin:2017jrc} for details. 
Natural coboundaries in $G$ and $K$ can be absorbed into field redefinitions and background counterterms. Modulo such coboundaries, the degree-two cochains are spanned by $E$, $F$, and $w_2$, and the degree-three cochains by their Bocksteins. 
The $\Z_2^{m}$ charge of $W$ fixes the coefficient of $F$ in $G$ to one, leaving the five $\Z_2$ coefficients undetermined yet.

Let us consider the anomaly matching. In parallel with Section~\ref{sec:ir-action}, the relabelings $b\to b+\kappa$ and $a\to a+\nu$ turn the shifts $K\to K+\delta\kappa$ and $G\to G+\delta\nu$ into the phases $(-1)^{\int G\cup\kappa}$ and $(-1)^{\int\nu\cup K}$, respectively. The inflow density is therefore $G\cup K$. 
Its expansion contains nine products of a degree-two class with a Bockstein. These products however do not define independent anomalies. On a closed oriented five-manifold $Y$, they obey \cite{Wan:2018bns}
\begin{align}
\int_Y x\cup\beta(y) = \int_Y y\cup\beta(x)\,,
\quad
\int_Y x\cup\beta(x) = \int_Y w_2\cup\beta(x)\,, \quad
\int_Y\beta(y_4) = 0\,,
\label{eq:un-rel}
\end{align}
where $x,y$ are two-cocycles and $y_4$ is a four-cocycle, with all integrals understood modulo two. We provide the proofs of the above identities in Appendix~\ref{sec:proof}.

Using \eqref{eq:un-rel}, the nine products reduce to four anomaly functionals:
\begin{align}
I_{FE} &= \int_Y F\cup\beta(E)\,,
& I_{FF} &= \int_Y F\cup\beta(F)\,,
\nonumber \\
I_{EE} &= \int_Y E\cup\beta(E)\,,
& I_{ww} &= \int_Y w_2\cup w_3\,.
\label{eq:four_anomaly_functionals}
\end{align}
Their independence can be established on the mapping torus of complex conjugation on $\mathbb{CP}^2$  \cite{Wang:2018qoy}. Letting $u$ generate $H^2(Y,\Z_2)$, their values on the four background configurations $(E,F)\in\{0,u\}^2$ form a matrix of full rank. We do not need these functionals to generate the full anomaly group, since every anomaly arising in the linear class is already an explicit linear combination of them.

The anomaly of \eqref{eq:un-linclass} is therefore specified by
$c_{FE}I_{FE}+c_{FF}I_{FF}+c_{EE}I_{EE}+c_{ww}I_{ww}$, with
\begin{align}
\begin{split}
c_{FE} &= \sigma_E+\epsilon\,\sigma_F\,,
\\
c_{FF} &= \sigma_F+\sigma_w+\rho\,\sigma_F\,,
\\
c_{EE} &= \epsilon\,(\sigma_E+\sigma_w)+\rho\,\sigma_E\,,
\\
c_{ww} &= \rho\,\sigma_w\,,
\end{split}
\label{eq:un-coeffs}
\end{align}
where all coefficients are evaluated modulo two. See Appendix~\ref{app:linear} for the reduction. The anomaly-matching condition requires
$(c_{FE},c_{FF},c_{EE},c_{ww})=(1,0,0,0)$.
Of the thirty-two assignments of
$(\epsilon,\rho,\sigma_E,\sigma_F,\sigma_w)$, exactly four satisfy this condition:
\begin{align*}
A &= (0,0,1,0,0)\,,
& B &= (0,0,1,1,1)\,,
\\
C &= (1,1,1,0,0)\,,
& D &= (1,1,0,1,0)\,.
\end{align*}
The counterterm $S_{\rm ct}$ does not affect the enumeration, since its variation changes the anomaly representative by a coboundary and leaves all four coefficients invariant.

Solutions $C$ and $D$ are excluded by the line-matching condition. Both have $\epsilon=1$, which is the $\Z_2^e$ charge of $W$. Indeed, under an electric background transformation $E\to E+\delta\mu$, the relation $\delta a=G$ is only preserved by $a\to a+\epsilon\mu$. The line $W(\gamma)$ then acquires the phase $(-1)^{\epsilon\int_\gamma\mu}$.

There is also an obstruction to identifying $C$ or $D$ with $S_A$.
In both cases, $G=w_2$ and $K=0$ when $E=F=0$. 
Summing over $a$ then restricts $b$ to be closed.
We can then argue that their partition functions vanish on $\mathbb{CP}^2$, 
\begin{align}
\begin{split}
    Z[0,0] &= \sum_{a,b} \big( -1\big)^{\int_{\mathbb{CP}^2} \delta a \cup b + w_2 \cup b}\,,  
    \\ &=
    \sum_{a,b'} \big( -1\big)^{\int_{\mathbb{CP}^2} \delta a \cup b' + w_2 \cup b' + w_2\cup w_2} = - Z[0,0] \,.
\end{split}    
\end{align}
Note here that the relabelling $b' = b+w_2$ flips the sign of every summand due to the relation  $\int_{\mathbb{CP}^2}w_2\cup w_2=1$. By contrast, the partition function of $S_A$ is nonzero on the same background. Field redefinitions, counterterms, and invertible factors cannot turn a nonzero partition function into a vanishing one.

The remaining solutions $A$ and $B$ both have $\epsilon=\rho=0$. Solution $A$ is $S_A$ \eqref{eq:Smin}, while solution $B$ is
\begin{align}
S_B = S_A+i\pi\int_M a\cup\big(\beta(F)+\beta(w_2)\big)\,.
\label{eq:un-SB}
\end{align}
They differ only in the term coupled to $a$. We determine their relation in the next subsection.

\noindent\textbf{The gravitational deformation.}\ \label{sec:w2b}\label{cl:w2b}
The coefficient $\rho$ determines whether $w_2$ can be involved in the constraint on $a$. Adding $i\pi\int_M w_2\cup b$ to $S_A$ turns $\delta a=F$ to $\delta a=F+w_2$ and add $\int_Y w_2\cup\beta(E)$ to the anomaly. By the second relation in \eqref{eq:un-rel}, it equals $I_{EE}$. It is indeed nonzero on the Wu manifold $SU(3)/SO(3)$ with $E=w_2$: since $\beta(w_2)=w_3$ on an oriented manifold, the integral results in $\int_Y w_2\cup w_3=1$. We notice that the contribution vanishes at $E=0$. It is therefore not a purely gravitational phase, but depends nontrivially on the electric background.  

Within the linear class, setting $\epsilon=0$ in \eqref{eq:un-coeffs} leads to $\sigma_E=1$ from $c_{FE}=1$ and then $\rho=0$ from $c_{EE}=0$. 
The anomaly and the charges of $W$ thus exclude a gravitational shift of its flatness constraint. The condition $\delta a=F+w_2$ is often interpreted as modifying the statistics of $W$ on non-spin manifolds \cite{Thorngren:2014pza}, but our argument does not rely on this interpretation. Section~\ref{sec:lines} discusses the same deformation from the ultraviolet perspective.

\subsection{Two solutions and the invertible factor}
\label{sec:un-B}

We now compare $S_A$ and $S_B$ and construct the invertible factor that relates them. First consider the partition functions $Z_A$ and $Z_B$ without operator insertions. One can argue that both vanish unless $F$ is exact, since the sum over $b$ imposes $\delta a=F$. For $F=\delta a_0$, write $a=a_0+z$ with $z$ a cocycle. The extra term in $S_B$ then splits into contributions from $a_0$ and $z$. We notice that the latter vanishes because $\beta(F)$ is exact and
$\int_{M_4} z\cup\beta(w_2)=\int_{M_4} z\cup w_3=0$
for every one-cocycle $z$ on a closed oriented four-manifold. 
Hence each summand in $Z_B$ differs from the corresponding summand in $Z_A$ by the same sign. This also holds with any set $\Gamma$ of closed Wilson lines inserted,
\begin{align}
    Z_B[E,F,w_2;\Gamma]&= (-1)^{\Theta_B(F)}\, Z_A[E,F,w_2;\Gamma] \,,
\end{align}
where
\begin{align}
\Theta_B(F) = \int_M a_0\cup\big(\beta(F)+\beta(w_2)\big)\,,
\qquad \delta a_0=F\,.
\label{eq:un-ratio}
\end{align}
The phase factor \eqref{eq:un-ratio} is independent of the choice of $a_0$, and nontrivial in general.

No local counterterm can reproduce this phase factor. We assign an unknown value to each possible background configuration on a four-simplex and sum these local contributions over $M_4$. Requiring the resulting phase to match the phase factor for every background then gives linear equations for the assigned values, which have no solution over $\Z_2$. As a check, we applied the same method to a phase generated by a known local counterterm and obtained a solution. See Appendix~\ref{app:TD} for details. The models A and B are thus inequivalent modulo natural local counterterms.

The phase factor nevertheless can be understood as the partition function of an invertible theory of the form \eqref{eq:un-TD} with 
\begin{align}
    D &= F\cup\beta(F)+F\cup\beta(w_2)\,.
\label{eq:un-stack}
\end{align}
We denote this factor by $T^F$, 
\begin{align}
    T^F[M_4;E,F,w_2] = \exp{\Big( i\pi \int_{X_5}\, F \cup \beta(F)+ F\cup\beta(w_2) \Big)}\ .
\label{eq:un-stack1}
\end{align}
The model $B$ then can be described as the model $A$ stacked with $T^F$.
By the first two relations in \eqref{eq:un-rel}, the density \eqref{eq:un-stack} indeed integrates to zero on closed oriented five-manifolds. 
When $\partial X_5=M_4$ and $F$ is exact, we extend $a_0$ over $X_5$, and  \eqref{eq:un-stack1} then reduces to $\Theta_B(F)$. 

\noindent\textbf{The magnetic surface.}
We also have to consider magnetic surfaces. 
Let $\hat\Sigma$ be the cocycle dual to $\Sigma$, and define the total magnetic background $F_t=F+\hat\Sigma$. 

In the model $A$ the partition function with the bare surface $U(\Sigma)$ is the same as the partition
function without the surface at the new background $F_t\equiv F+\hat\Sigma$. Explicitly, one can show that
\begin{align}
    Z_A[\widetilde E,F;U(\Sigma)] \equiv \sum_{a,b} e^{S_A[a,b,\widetilde E,F] + i\pi \int_{\Sigma}b} = Z_A[\widetilde E, F+\hat \Sigma;1] \,. 
\end{align}
On the other hand, the same identification does not hold for the model $B$. 
The coefficient of $a$ in $S_B$ contains $\beta(F)$ rather than $\beta(F_t)$. 
As shown in Appendix~\ref{app:cochain},  the difference between two Bocksteins is $\beta(\hat\Sigma)$ up to a certain coboundary.  Taking the difference into account, one finds
\begin{align}
Z_B[\widetilde E,F;U(\Sigma)]
\simeq \sum_{a,b} e^{S_B[a,b,\widetilde E,F_t]+i \pi \int_{M_4}a\cup\beta(\hat\Sigma)}
= Z_B[\widetilde E,F_t;W(\gamma(\Sigma))]\ ,
\end{align}
where $\simeq$ denotes equality up to a factor depending only on the backgrounds. 
In other words, the partition function with the bare surface of the model $B$ equals the partition
function at $F_t$ with an extra line $W$ along the curve $\gamma(\Sigma)$ dual to the class of $\beta(\hat\Sigma)$.

For an embedded surface this curve represents $w_1(\Sigma)$\footnote{For a closed embedded surface $i:\Sigma\hookrightarrow M_4$
with normal bundle $\nu$, the Thom identity gives
\begin{equation}
\beta[\hat\Sigma]
=\mathrm{Sq}^1[\hat\Sigma]
=i_!\bigl(w_1(\nu)\bigr)
=i_!\bigl(w_1(T\Sigma)\bigr),
\end{equation}
where $i_!$ denotes the mod-two Gysin map, $Sq^1$ is the first Steenrod square. 
We used for the last equality the orientability of $M_4$.
Thus $\gamma(\Sigma)$ may be chosen as a curve on $\Sigma$ Poincaré dual to $w_1(T\Sigma)$, viewed inside $M_4$.}. The class vanishes for orientable surfaces. As a non-orientable example, let us take $\Sigma=\RP^2\times{\rm pt}$ in the $\RP^3\times S^1$ of Section~\ref{sec:setup-example}. Its Poincar\'e dual is $\hat\Sigma=u\cup v$, and \eqref{eq:ex-bock} gives $\beta(\hat\Sigma)=u^2\cup v$. 
The extra line $W$ thus runs along the nontrivial cycle inside $\RP^2$. We set $F=\hat\Sigma$ so that the total background $F_t$ vanishes. The partition function of the model $A$ in the presence of the bare surface is then nonzero, since all flat configurations of $a$ contribute with the same sign. In the model $B$, the extra line $W$ gives $(-1)^{\int[a]\cup u^2\cup v}$. It is
$-1$ for $[a]=u$ and $u+v$ and $1$ for other two classes $[a]=0$, $[a]=v$ by \eqref{eq:ex-ring}. 
Since each class contains the same number of flat configurations, the corresponding partition function vanishes.

To obtain the stacking relation, we dress the surface of the model $B$ with the above line $W$ and a local background phase as follows,
\begin{align}
U_B^{\ast}(\Sigma)\;=\;U(\Sigma)\;
(-1)^{\int_{M_4} a\cup\beta(\hat\Sigma)\;+\;\int_{M_4} F_t\cup(F\cdot\hat\Sigma)}\,.
\label{eq:un-dress}
\end{align}
Here $F\cdot\hat\Sigma$ is the simplexwise product of two cochains $F$ and $\hat\Sigma$. The dressed surface is invariant under the dynamical gauge transformations because $\beta(\hat\Sigma)$ is closed. With the dressing, one obtains 
\begin{align}
\begin{split}
Z_B\big[E,F,w_2; U_B^{\ast}(\Sigma);\Gamma\big]
= T^F\big[M;F+\hat\Sigma,w_2\big]\, Z_A\big[E,F,w_2;U(\Sigma);\Gamma\big]
\end{split}
\label{eq:un-dressed}
\end{align}
for every $E$, every $w_2$, every closed surface cocycle, and every set of closed lines. The factor $T^F$ is evaluated at the total magnetic background $F_t$. 
The derivation of \eqref{eq:un-dress} is given in Appendix~\ref{app:surface}.

\subsection{Beyond the linear class}
\label{sec:un-nonlin}

The linear analysis leaves open whether nonlinear couplings give further inequivalent
theories. We have examined this question only for a limited class of deformations, and we summarize the results here. The class and the checks are briefly given in
Appendix~\ref{app:search}.

We keep the BF term fixed and add $\Z_2$ combinations of degree-four terms with two or three factors. At least two factors depend on the dynamical fields, and Bocksteins act only on the backgrounds. Nonlinear terms built from $a$ alone give nothing beyond the model $B$ and counterterms. Terms built from $b$ alone give one further solution,
\begin{align}
S_{B^\ast}=S_A+i\pi\int_{M_4}\Big[\,b\cup b+b\cupone\delta b+b\cup w_2\,\Big]\,.
\label{eq:un-Bstar}
\end{align}
On the constraint $\delta b=\beta(E)$, one can argue that the additional term does not depend on $b$. 
See Appendix~\ref{app:search} for details. It multiplies the partition function by a phase of the backgrounds alone. 
On every background  tested, this phase is the invertible factor $T^E$ of the form
\eqref{eq:un-TD} with 
\begin{align}
D=\beta(E)\cup_1\beta(E)+\beta(E)\cup w_2\,,
\label{eq:un-stack2}
\end{align}
and no natural counterterm reproduces it. The model $B^\ast$ is therefore a second
example of a theory equivalent to $S_A$ only up to invertible stacking. Combining these
$b$-sector terms with the linear couplings of $a$ gives nothing new in the same sense.

These checks support uniqueness up to invertible stacking but do not prove it. They use
sampled configurations on a few triangulations and compare partition functions rather
than correlators. They do not cover terms that mix $a$ and $b$. Nor do they cover
nonlinear terms in both fields at once. They also assume that the four functionals of
Section~\ref{sec:un-linear} detect every relevant anomaly. A general analysis of
nonlinear actions is left for future work.

\section{Line Statistics and the Ultraviolet Match}
\label{sec:lines}

In Section~\ref{sec:un-equiv} we required the deconfined line $W$ to be a boson, as the
infrared image of the 't~Hooft line $(0,2)$. In Section~\ref{sec:un-linear} anomaly
matching excluded the gravitational deformation $\delta a=F+w_2$. This deformation changes
the statistics of $W$ on non-spin manifolds, where the statistics of lines is not fixed by
the charges alone. Here we determine the statistics of the genuine lines of $(SU(4)/\Z_2)_0$ following
\cite{Ang:2019txy}. We then show that the gravitational deformation describes a different
ultraviolet theory, in which the 't~Hooft line is fermionic.

Let us first recall how the statistics of lines is constrained. We encode the statistics
of a line with charges $x=(e,m)$ in $s(x)\in\Z_2$. Here $s=0$ for a boson and $s=1$ for a
fermion. For two mutually local genuine lines one has
\begin{align}
s(x+y)=s(x)+s(y)+\langle x,y\rangle \pmod 2\,,
\label{eq:fusion}
\end{align}
where the charges are added as integers and $\langle x,y\rangle$ is the integral Dirac
pairing \eqref{eq:pairing}. The last term comes from the angular momentum
$\langle x,y\rangle/2$ carried by the electromagnetic field of a charge and a monopole. Two
bosons with odd pairing therefore fuse to a fermion. Once the statistics of the generating
lines are fixed, \eqref{eq:fusion} determines the statistics of all genuine lines.

As a simple example, let us consider $SO(3)_+$ Yang--Mills theory. We label the lines of
$SU(2)$ by $(e,m)$. Here $e$ is twice the isospin, and the basic 't~Hooft line of $SO(3)$
has $m=1$. The pairing is then $(em'-e'm)/2$. The genuine lines are generated by the
adjoint Wilson line $(2,0)$ and the 't~Hooft line $(0,1)$. Both are bosons in the
conventional theory. Since their pairing is one, \eqref{eq:fusion} makes the dyon $(2,1)$
a fermion. This is the spin-from-isospin effect
\cite{Jackiw:1976xx,Hasenfratz:1976gr,Goldhaber:1976dp}. Note that $(0,1)$ and $(2,1)$
have the same charges modulo two but different statistics. Following \cite{Ang:2019txy} we
keep the charges modulo four. Note also that on non-spin manifolds one may instead take
$(0,1)$ to be a fermion. We will meet the same choice below.

Let us now turn to $(SU(4)/\Z_2)_0$. The lattice $L_0=\{(0,0),(2,0),(0,2),(2,2)\}$ of Section~\ref{sec:setup-lines} specifies the charges of its genuine lines modulo four on spin manifolds. 
On non-spin manifolds, we also have to specify their statistics. 
The Wilson line is a boson in the conventional gauging \eqref{eq:uv-Z},
and we keep $s(2,0)=0$. The 't~Hooft line $(0,2)$ may then be a boson or a fermion. Since
$\langle(2,0),(0,2)\rangle=1$, the rule \eqref{eq:fusion} fixes the statistics of the dyon
as
\begin{align}
s(2,2)=s(2,0)+s(0,2)+1=1+s(0,2) \pmod 2\,.
\label{eq:stats}
\end{align}
One thus finds two theories with the same lattice $L_0$. In the first the lines $(2,0)$
and $(0,2)$ are bosons and $(2,2)$ is a fermion. In the second $(0,2)$ is a fermion and
$(2,2)$ is a boson. In terms of the charges the two assignments read
\begin{align}
s(e,m)=\frac{em}{4}\,,\qquad s'(e,m)=\frac{em}{4}+\frac{m}{2} \pmod 2\,,
\qquad (e,m)\in L_0\,.
\label{eq:theta}
\end{align}
Since $e$ and $m$ are even on $L_0$, both are well defined modulo four. Let us check
\eqref{eq:fusion} for $s$. For $x=(e,m)$ and $y=(e',m')$ in $L_0$ one finds
\begin{align}
\begin{split}
s(x+y)-s(x)-s(y) &= \frac{em'+e'm}{4}
\\
& = \langle x,y\rangle \pmod 2\,.
\end{split}
\label{eq:lines-quadratic}
\end{align}
We used for the last equality that $e'm/2$ is even on $L_0$. The extra term $m/2$ in $s'$
is linear in the charges, so $s'$ obeys \eqref{eq:fusion} as well. 

The above two theories differ by a discrete theta angle \cite{Ang:2019txy}. At $E=0$ the field
$b$ in \eqref{eq:uv-Z} is closed. The discrete theta term then reads
\cite{Kapustin:2013qsa}
\begin{align}
\frac{i\pi k}{2}\int_{M_4}P(b)\,,\qquad k\in\Z_4\,.
\end{align}
The reduction of $P(b)$ modulo two is $b\cup b$. By the Wu formula one has
$\int_{M_4}b\cup b=\int_{M_4}w_2\cup b$ modulo two. The shift $k\to k+2$ 
multiplies each term of \eqref{eq:uv-Z} by \cite{Hsin:2018vcg}
\begin{align}
(-1)^{\int_{M_4}w_2\cup b}\,.
\label{eq:choice_tHooft}
\end{align}
This factor is trivial on spin manifolds, since $w_2=0 \bmod 2$. Therefore, the two theories with $k$ and $k+2$ differ on non-spin manifolds. We can also look at the spin of line operators. Based on \eqref{eq:choice_tHooft}, attaching a $w_2$ surface to every line with odd $m/2$ reverses its statistics \cite{Ang:2019txy}. 
Namely, it adds $m/2$ to $s$ and turns $s$ into $s'$ of \eqref{eq:theta}. 
The conventional gauging \eqref{eq:uv-Z} gives the bosonic 't~Hooft line.
We then define $(SU(4)/\Z_2)_2$ by inserting the factor \eqref{eq:choice_tHooft} into
\eqref{eq:uv-Z} where the 't Hooft line becomes fermionic. 
Unlike the discrete theta term, this factor is well defined even for $E\neq0$, where $b$ obeys $\delta b=\beta(E)$ and is not closed. 

In $(SU(4)/\Z_2)_0$, the deconfined line $(0,2)$ is a boson. It is neutral under $\Z_2^{e}$
and has charge one under $\Z_2^{m}$. The infrared line $W$ thus satisfies the line-matching
condition of Section~\ref{sec:un-equiv}. The dyon $(2,2)$ is a fermion, but it obeys an
area law and imposes no condition on the infrared theory.

Let us now consider the infrared limit. Suppose that $(SU(4)/\Z_2)_0$ flows to $S_A$ for all
backgrounds up to the equivalence of Section~\ref{sec:un-equiv}. Note that the factor
\eqref{eq:choice_tHooft} combines with the coupling $F\cup b$ in \eqref{eq:uv-Z}. One then
finds the exact relation
\begin{align}
\begin{split}
Z'_{\rm UV}[\widetilde E,F]
&= \sum_b Z_{SU(4)}\big[\widetilde E+2b\big]\,(-1)^{\int_{M_4}(F+w_2)\cup b}
\\
&= Z_{\rm UV}[\widetilde E,F+w_2]\,.
\end{split}
\label{eq:lines-uv-shift}
\end{align}
Here $Z'_{\rm UV}$ denotes the partition function of $(SU(4)/\Z_2)_2$. Since $S_A$ depends
on $F$ only through $F\cup b$, we expect $(SU(4)/\Z_2)_2$ to flow to
\begin{align}
S'_A=S_A+i\pi\int_{M_4}w_2\cup b\,.
\label{eq:lines-ir-twist}
\end{align}
This is precisely the gravitational deformation of Section~\ref{sec:un-linear} with
$\rho=1$. The constraint on $a$ now reads $\delta a=F+w_2$. At $F=0$, the infrared line $W(\gamma)$ is then no longer topological by itself. 
Moving $\gamma$ across a surface $D$ multiplies $W(\gamma)$ by $(-1)^{\int_D w_2}$. Instead we can describe the topological operator as a line attached to a $w_2$ surface,
\begin{align}
\widehat W(\gamma)=(-1)^{\int_\gamma a+\int_\Sigma w_2}\,,\qquad \partial\Sigma=\gamma\,.
\label{eq:line-fermion}
\end{align}
%
What the surface term does is to provide extra data to define the line on a non-spin manifold. 
To see this, let us consider two surfaces $\Sigma$ and $\Sigma'$ with the same boundary $\gamma$. One can find
\begin{align}
\widehat W_{\Sigma}(\gamma)=(-1)^{\int_{\Sigma\cup\overline{\Sigma'}}w_2}\,\widehat W_{\Sigma'}(\gamma)\,,
\label{eq:W-surface-choice}
\end{align}
where $\overline{\Sigma'}$ denotes $\Sigma'$ with the opposite orientation. The sign becomes $-1$ when $\Sigma\cup\overline{\Sigma'}$ wraps a two-cycle where $w_2$ is non-trivial. This reflects the fermionic nature of the line on a non-spin manifold \cite{Thorngren:2014pza}, which is in perfect agreement with the fermionic 't~Hooft line of $(SU(4)/\Z_2)_2$. Note also that the anomaly of
\eqref{eq:lines-ir-twist} differs from \eqref{eq:ir-inflow}. Its inflow action reads
\begin{align}
S'_5=i\pi\int_{X_5}\big(F+w_2\big)\cup\beta(E)\,.
\end{align}
On a closed oriented five-manifold the extra term integrates to $I_{EE}$ by
\eqref{eq:un-rel}. Applying the lift argument of Section~\ref{sec:ir-action} to
\eqref{eq:lines-uv-shift}, one obtains the same inflow action in the ultraviolet.

We found that the gravitational deformation of Section~\ref{sec:un-linear} describes the
infrared limit of $(SU(4)/\Z_2)_2$ rather than that of $(SU(4)/\Z_2)_0$. The anomaly and the
line statistics then give two independent checks of \eqref{eq:Smin}. Within the linear
class, anomaly matching and the no $\Z_2^e$ charge of $W$ require $\rho=0$. Independently,
the deconfined line of $(SU(4)/\Z_2)_0$ is a boson. The deformation with $\rho=1$ would make
$W$ a fermion. The two results agree. They support \eqref{eq:Smin} as the infrared theory
of $(SU(4)/\Z_2)_0$, but the renormalization group flow itself remains an assumption.

\section{Boundary Phases of the Confining Vacuum}
\label{sec:boundary}

Here we study the boundaries of the confining vacuum of $(SU(4)/\Z_2)_0$. 
The two simplest gapped boundaries are the $e$-condensed boundary on which the
line $W$ can end, and the $m$-condensed boundary on which the surface $U$ can end.
Each of them breaks one of the two one-form symmetries. 
The $e$-condensed boundary breaks $\Z_2^{m}$ while the $m$-condensed boundary breaks $\Z_2^{e}$.
A boundary that preserves both symmetries needs topological degrees of freedom of its own. 
The simplest such boundary is a wall that carries a $2{+}1$-dimensional toric code glued diagonally to the bulk. 
With the backgrounds switched on, the theory on the wall requires additional boundary data beyond the bulk backgrounds $E$ and $F$. 
This dependence is made manifest in the anomaly inflow picture where the wall exists relative to a membrane \cite{Freed:2012bs}.
At vanishing backgrounds, the wall and the $e$-condensed boundary are the two ends of a
one-parameter family of boundaries. The transition between them is continuous and is
described by the Ising$^*$ \cite{Schuler:2016kuw}, the three-dimensional Ising model whose $\Z_2$ is gauged by the bulk gauge field. 
In other words, the confining vacuum of our interest also admits a critical boundary that can be reached by tuning a single parameter. 

Section~\ref{sec:bd-forms} sets up the problem with differential forms and derives the toric-code wall.
Section~\ref{sec:bd-lift} writes the wall on cochains and introduces the membrane.
Section~\ref{sec:bd-interp} constructs the family and its Ising$^*$ transition.

\subsection{Condensed boundaries and the toric-code wall}
\label{sec:bd-forms}

We begin with differential forms, where the structure of the problem is most transparent.
However, the form language is blind to torsion. We return to this point at the end of the
subsection.

Let $M_4$ be a compact oriented four-manifold with boundary $N_3=\partial M_4$, oriented so that $\int_{M_4}d\omega=\int_{N_3}\omega$. We write $A$ and $B$ for the restrictions of $a$ and $b$ to $N_3$. In this subsection $a$ and $b$ are compact $U(1)$ gauge fields of degrees one and two, with the BF action 
\begin{align}
S_{\rm bulk}=\frac{in}{2\pi}\int_{M_4}da\wedge b\,.
\label{eq:fm-bulk}
\end{align}
Here $n$ is a nonzero integer, and $n=2$ gives the $\Z_2$ gauge theory of
Section~\ref{sec:ir-action} with the backgrounds off.  
The action is the continuum counterpart of the term $\delta a\cup b$ of \eqref{eq:Smin}. 
Here we rescaled $a$ and $b$ so that \eqref{eq:fm-bulk} has the conventional normalization. Note that
\begin{align}
\begin{split}
S_{\rm bulk}+S_{\rm bd}&=\frac{in}{2\pi}\int_{M_4}a\wedge db\,,
\\
S_{\rm bd}&=-\frac{in}{2\pi}\int_{N_3}A\wedge B\,.
\end{split}
\label{eq:fm-polar}
\end{align}
The two forms of the action, \eqref{eq:fm-bulk} and \eqref{eq:fm-polar}, differ by the boundary term $S_{\rm bd}$. Let us start from $S_{\rm bulk}$.

We write the variation as $\boldsymbol\delta$ to keep it apart from the exterior derivative $d$ and from the coboundary $\delta$. One finds
\begin{align}
\boldsymbol\delta S_{\rm bulk}
=\frac{in}{2\pi}\int_{M_4}\big(\boldsymbol\delta b\wedge da+\boldsymbol\delta a\wedge db\big)
+\frac{in}{2\pi}\int_{N_3}B\wedge\boldsymbol\delta A\,.
\label{eq:fm-var2}
\end{align}
The bulk term vanishes on flat connections while the boundary term becomes
\begin{align}
\mathcal{R}=\frac{in}{2\pi}\int_{N_3}B\wedge\boldsymbol\delta A\,.
\label{eq:fm-theta}
\end{align}
In order to have a consistent variational principle, a consistent boundary has to remove $\mathcal R$, either by a boundary condition or by a boundary action. 

There are two simple boundary conditions. The first fixes the restriction
of $a$,
\begin{align}
A=A_0\,,\qquad \boldsymbol\delta A=0\,,
\label{eq:fm-dirA}
\end{align}
and the second sets the restriction of $b$ to zero,
\begin{align}
B=0\,.
\label{eq:fm-dirB}
\end{align}
Both remove $\mathcal R$. Holding $B$ at a nonzero value $B_0$ instead requires the boundary
term $S_{\rm bd}$, and the leftover term becomes
\begin{align}
\mathcal{R}+\boldsymbol\delta S_{\rm bd}=-\frac{in}{2\pi}\int_{N_3}A\wedge\boldsymbol\delta B\,.
\label{eq:fm-thetaB}
\end{align}

Each of these conditions breaks one of the two symmetries of the $\Z_2$ gauge theory. The
surface $U$ \eqref{eq:ir-op} shifts $a\to a+\nu$ and acts on the line $W$ \eqref{eq:ir-op}, and we call this the $U$-symmetry. The line $W$ shifts $b\to b+\mu$ and acts on $U$, and we call this the $W$-symmetry. A boundary preserves a symmetry when its generator stays topological after ending on the boundary, as reviewed in Appendix~\ref{sec:sb-z2}. 

Let a surface $\Sigma$ end on $N_3$ along a curve, and move it to a nearby surface $\Sigma'$ that also ends on $N_3$. With the strip $D\subset N_3$  between the two end curves, one shows  
\begin{align}
U(\Sigma')\,U(\Sigma)^{-1}=(-1)^{\int_D B}\,.
\label{eq:fm-UU}
\end{align}
Moving the endpoint of a line $W(\gamma)$ along a path $P\subset N_3$ similarly gives
\begin{align}
W(\gamma')\,W(\gamma)^{-1}=(-1)^{\int_P A}\,.
\label{eq:fm-WW}
\end{align}
For the first condition with $A_0=0$, the field $B$ is free on $N_3$. The end of $U$ is then
pinned, and the $U$-symmetry is broken. The line $W$ instead ends on the identity operator.
Its endpoint moves freely, and the $W$-symmetry is preserved. For the second condition the
roles are reversed. The end of $W$ is pinned, and $U$ ends on the identity operator. 

In the present work, the first boundary condition is referred to as the $e$-condensed boundary while the second as the $m$-condensed boundary. Gapped boundaries of four-dimensional $\mathbb{Z}_2$ gauge theory were studied previously in~\cite{Luo:2022krz} at $E,F=0$.

With the backgrounds on, the bulk equations read
\begin{align}
da=F\,,\qquad db=\beta_0(E)\,.
\label{eq:fm-twist}
\end{align}
Here we treat $\beta_0(E)$ as if it were a closed three-form depending on $E$. 
This is a heuristic simplification of $\beta(E)$, since $\beta(E)$ is a torsion class with no de Rham representative.
In Section~\ref{sec:bd-lift}, we set $\beta_0(E)=\beta(E)$ and treat it properly as a cochain.
Restricted to the boundary, \eqref{eq:fm-twist} give
\begin{align}
dA=F_{N}\,,\qquad dB=\beta_0(E)_{N}\,,
\label{eq:fm-inherit}
\end{align}
where the subscript $N$ denotes the restriction to $N_3$. The $e$-condensed boundary
therefore requires
\begin{align}
F_N=0\,,
\label{eq:fm-selF}
\end{align}
and the $m$-condensed boundary requires $\beta_0(E)_N=0$. Holding $B$ at $B_0$ instead requires
$dB_0=\beta_0(E)_N$. Backgrounds are fixed by hand, so these conditions are selection rules
rather than back-reactions. For instance, \eqref{eq:fm-selF} says that the $e$-condensed
boundary does not exist on backgrounds with $F_N\neq0$.

Let us now relate the $U$- and $W$-symmetries to the symmetries of ultraviolet Yang--Mills theory. The surface $U$ is the infrared image of the generator $U_m$ of $\Z_2^{m}$, and $F$ is its background. The $e$-condensed boundary therefore breaks $\Z_2^{m}$. The electric symmetry needs one more step. As discussed in Section~\ref{sec:ir-matching}, $\Z_2^{e}$ has no operator of its own in the infrared limit. It acts only through the coupling $a\cup\beta(E)$ of \eqref{eq:Smin}, so the background of the $W$-symmetry is $\beta(E)$ rather than $E$. In the absence of an operator whose end we could move, we can use the backgrounds instead. One notices that moving the end of a symmetry operator along the boundary is equivalent to a background gauge transformation whose parameter does not vanish on the boundary, as explained in Appendix~\ref{sec:sb-bg}. As in Section~\ref{sec:ir-action}, a shift of the lift $\widetilde E\to\widetilde E+2\lambda$ moves $\beta(E)$ by $d\lambda$. As we argued there, this shift is accompanied by $b\to b+\lambda$. The conditions $B=0$ and $B=B_0$ forbid this shift on $N_3$ unless $\lambda$ vanishes there. The $m$-condensed boundary therefore breaks $\Z_2^{e}$.

A boundary term built from $A$ alone cannot preserve both $\Z_2^{e}$ and $\Z_2^{m}$. If $I[A]$ is such a boundary term with $\boldsymbol\delta I=\int_{N_3}\boldsymbol\delta A\wedge J_I[A]$, stationarity requires $\tfrac{in}{2\pi}B+J_I[A]=0$, which is again a boundary
condition.\footnote{For the boundary Chern--Simons term $I[A]=\frac{i\ell}{4\pi}\int_{N_3}A\wedge dA$ the condition reads $nB+\ell\,dA=0$.} 
The underlying reason is easy to understand in terms of endpoints. 
On a gapped boundary without degrees of freedom of its own, a bulk operator either ends on the identity or does not end at all. 
Since the line $W$ and the surface $U$ link with the sign $-1$, they cannot both end on the identity \cite{Hsin:2026jcs}. 
Such a boundary therefore lets $W$ end, or $U$ end, or some combination of them. 
The symmetry that acts on the ending object is then broken, as we saw for the $e$- and $m$-condensed boundaries. In fact, this is an example of the general statement that anomalous
symmetries cannot all be preserved by a boundary without degrees of freedom of its own
\cite{Thorngren:2020yht}

A boundary with topological degrees of freedom of its own can avoid this difficulty. 
Neither $W$ nor $U$ has to end on the identity. 
Instead they are identified with lines of a boundary topological order, 
and the backgrounds $F$ and $\beta(E)$ become curvatures of the boundary fields. 
This is the basic idea of the wall. 
The mixed 't~Hooft anomaly nevertheless has a subtle consequence. As we will see in
Section~\ref{sec:bd-lift}, the wall depends on a membrane in the inflow geometry.

We look for a wall action $S_N$ with its own dynamical fields that obeys the
following three requirements.
\begin{itemize}
\item[(i)] The variation of $S_N$ cancels $\mathcal{R}$ \eqref{eq:fm-theta}, identically or through
boundary equations of motion.
\item[(ii)] The boundary equations force neither $F=0$ nor $\beta_0(E)=0$ on $N_3$. Any
trivialization of $\beta_0(E)$ that the boundary fields induce is dynamical and not fixed by
hand.
\item[(iii)] At fixed backgrounds, the dynamical gauge variations cancel even for gauge
parameters that do not vanish on $N_3$.
\end{itemize}
The third requirement excludes a shortcut. Switching the gauge parameters off at the
boundary would turn the boundary values of the bulk fields into physical degrees of freedom,
as for the Wess--Zumino--Witten boundary of Chern--Simons theory \cite{Witten:1988hf,Elitzur:1989nr}. In the present work, we prefer to introduce such
degrees of freedom as explicit fields.

With the backgrounds turned on, the bulk action reads 
\begin{align}
S_M[F,E]=\frac{in}{2\pi}\int_{M_4}\big[(da-F)\wedge b-a\wedge\beta_0(E)\big]\,.
\label{eq:fm-bulkcov}
\end{align}
Its variation gives \eqref{eq:fm-twist} and leaves the same boundary term $\mathcal R$. 
We propose the following wall action in the language of differential forms,
\begin{align}
S_N=\frac{in}{2\pi}\int_{N_3}\Big[\chi\wedge(A-x)-x\wedge\CC_E(y)+y\wedge F\Big]
+\frac{i\ell}{4\pi}\int_{N_3}x\wedge dx\,.
\label{eq:fm-answer}
\end{align}
Here $x$ and $y$ are compact one-form gauge fields on $N_3$, and $\chi$ is a two-form
Lagrange multiplier. We note that the wall fields transform together with the bulk fields. 
Under the zero-form and one-form gauge transformations one has
\begin{align}
\begin{split}
&a\to a+d\alpha\,,\qquad x\to x+d\alpha\,,
\\
&b\to b+d\Lambda\,,\qquad y\to y+\Lambda\,,\qquad \chi\to\chi-d\Lambda\,,
\end{split}
\label{eq:fm-gauge}
\end{align}
where $\alpha$ is a zero-form and $\Lambda$ a one-form on $M_4$, restricted to $N_3$ where
needed. The field $y$ thus shifts under the one-form transformation, much like a St\"uckelberg field. 
The electric background twists $y$ through a covariant curvature that obeys
\begin{align}
\begin{split}
d\,\CC_E(y)&=\beta_0(E)\,,
\\
\CC_E(y+\Lambda)&=\CC_E(y)+d\Lambda\,.
\end{split}
\label{eq:fm-CE}
\end{align}
Locally $\CC_E(y)=dy+\Gamma(E)$ with $d\Gamma(E)=\beta_0(E)$, and at $E=0$ it is simply $dy$.
The global construction is given on cochains in Section~\ref{sec:bd-lift}. 
The bulk term $(-F\wedge b)$ of \eqref{eq:fm-bulkcov} requires the boundary term $(y\wedge F)$ of \eqref{eq:fm-answer}, otherwise the one-form gauge symmetry \eqref{eq:fm-gauge} is not preserved. Finally, we set the Chern--Simons level $\ell$ to zero for now and return to it below.

Let us check the three requirements at fixed backgrounds. One can show that the variation is
\begin{align}
\begin{split}
\boldsymbol\delta\big(S_M+S_N\big)
&=\frac{in}{2\pi}\int_{M_4}\big[\boldsymbol\delta b\wedge(da-F)
+\boldsymbol\delta a\wedge\big(db-\beta_0(E)\big)\big]
\\
&\quad+\frac{in}{2\pi}\int_{N_3}\big[\boldsymbol\delta A\wedge(B+\chi)
+\boldsymbol\delta\chi\wedge(A-x)\big]
\\
&\quad-\frac{in}{2\pi}\int_{N_3}\big[\boldsymbol\delta x\wedge\big(\chi+\CC_E(y)\big)
-\boldsymbol\delta y\wedge(F-dx)\big]\,.
\end{split}
\label{eq:fm-full}
\end{align}
Setting each coefficient to zero gives the bulk equations \eqref{eq:fm-twist} and the
boundary equations
\begin{align}
A=x\,,\qquad \chi=-B\,,\qquad B=\CC_E(y)\,,\qquad dx=F\,.
\label{eq:fm-alleom}
\end{align}
These remove the boundary variation ${\mathcal R}$ \eqref{eq:fm-theta}, which is requirement (i). The boundary fields absorb
the backgrounds as their own curvatures, $dx=F$ and $dB=d\,\CC_E(y)=\beta_0(E)$. 
Neither background is forced to vanish, and the trivialization induced by $y$ is dynamical. 
This is the requirement (ii). For requirement (iii), we take the gauge transformations
one at a time. Under $a\to a+d\alpha$ and $x\to x+d\alpha$ one finds
\begin{align}
\Delta_\alpha S_M=-\frac{in}{2\pi}\int_{N_3}\alpha\,\beta_0(E)\,,
\qquad
\Delta_\alpha S_N=+\frac{in}{2\pi}\int_{N_3}\alpha\,\beta_0(E)\,.
\label{eq:fm-gauge0}
\end{align}
%
Under the one-form transformation of \eqref{eq:fm-gauge}, one also finds
\begin{align}
\begin{split}
\Delta_\Lambda S_M&=+\frac{in}{2\pi}\int_{N_3}\Lambda\wedge(dA-F)\,,
\\
\Delta_\Lambda S_N&=-\frac{in}{2\pi}\int_{N_3}\Lambda\wedge(dA-F)\,,
\end{split}
\label{eq:fm-gauge1}
\end{align}
and their sum vanishes without any equation of motion. The redundancy $y\to y+d\eta$ shifts
$S_N$ by the total derivative $d(\eta F)$, which integrates to zero on closed $N_3$. These checks concern the infinitesimal transformations given above. The wall action is defined globally at the cochain level, and its behavior under finite background transformations is discussed in Section~\ref{sec:bd-lift}.

The three requirements do not fix $\ell$. The term $x\wedge dx$ is invariant under the one-form transformation. 
With nonzero $\ell$, the boundary equations read $B=\CC_E(y)-\frac{\ell}{n}F$. 
Since $dF=0$, it still leads to the relation $dB=\beta_0(E)$.
That is to say, no value of $\ell$ forces a background to vanish.

What $\ell$ does affect is the statistics of the lines on the wall.
For a bosonic theory, large gauge invariance requires $\ell\in2\Z$.  
In order to make the discussion simple, let us first set $E=F=0$ and $n=2$. 
The wall is then an abelian Chern--Simons theory of the two fields $(x,y)$ with
\begin{align}
K=\begin{pmatrix}\ell&-2\\-2&0\end{pmatrix},
\label{eq:fm-Kmatrix}
\end{align}
It is well-known that a line $\exp\big(i q_1\oint x+i q_2\oint y\big)$ with integer charge  $q=(q_1,q_2)$ has spin
\begin{align}
\theta_q=\exp\big(i\pi\,q^{T}K^{-1}q\big).
\label{eq:fm-spin}
\end{align}
We call $e=\exp(i\oint x)$  the charge line while $m=\exp(i\oint y)$ the flux line. In other words, the holonomy of $x$ around $m$ is $-1$.  
The lines of unit $\Z_2$ flux are $m$ and $em$, and \eqref{eq:fm-spin} gives their statistical spin
\begin{align}
\theta_m=e^{-i\pi\ell/4}\,,\qquad \theta_{em}=-e^{-i\pi\ell/4}\,.
\label{eq:fm-fluxspin}
\end{align}
For $\ell\equiv0 \bmod 4$, one of them is a boson, and the wall becomes the toric code. 
On the other hand, both are semions with spins $\pm i$ for $\ell\equiv2 \bmod 4$,  and the wall carries the double-semion order. 

Let us now consider the line on which the magnetic surface $U$ ends.
Since $A=x$ on the wall, a surface $U$ ending on $N_3$ induces an
$x$-holonomy of $-1$ around its boundary curve. Its boundary must
therefore be one of the two unit-flux lines, $m$ or $em$.
Given that the bulk surface $U$ has trivial self-braiding in Section~\ref{sec:setup-lines}, it might be natural to choose its boundary line to be bosonic as well. This motivates choosing $\ell=0\pmod{4}$, for which one of the two flux lines is a boson and the wall theory becomes the toric code. 
For $\ell=2\pmod{4}$, both possible lines are semions. 
We therefore take $\ell=0$ in what follows. We want to emphasize that this is an additional choice of boundary theory and does not follow from requirements~(i)--(iii) alone.

Integrating out $\chi$ imposes $A=x$. At $\ell=0$ and $E=F=0$, the wall action reduces to
\begin{align}
S_N^{(0)}=-\frac{in}{2\pi}\int_{N_3}x\wedge dy\,,
\label{eq:fm-BF}
\end{align}
a $2{+}1$-dimensional BF theory at level $n$ with the sign opposite to the bulk. Given the
diagonal identification $A=x$, the line $e=e^{i\oint x}$ is the bulk line $W$ pushed onto the wall. 
It is a genuine line on $N_3$. On the other hand, the bulk surface $U$ ending on $N_3$ is now dressed by the line $m=e^{i\oint y}$, 
\begin{align}
\widetilde U(\Sigma)=\exp\Big(i\int_\Sigma b-i\oint_{\partial\Sigma}y\Big)\,.
\label{eq:fm-Utilde}
\end{align}
Note that \eqref{eq:fm-Utilde} is gauge invariant. Thus, the braiding on the wall can be understood as the inverse of the linking phase in the bulk.
The wall action \eqref{eq:fm-BF} is that of the toric code at $n=2$ \cite{Kitaev:1997wr}.

Finally, the differential form language cannot see the torsion class $\beta(E)$. 
This is because the class of $\beta(E)$ always vanishes on a closed oriented $N_3$\footnote{The class of $\beta(E)$ is the reduction modulo
two of the integral Bockstein of $E$. This is a torsion class in $H^3(N_3,\Z)\simeq\Z$. It thus
vanishes on $N_3$.}. 
We can therefore express $\beta(E)=\delta\Gamma$ on $N_3$ for some cochain $\Gamma$.
This does not mean that $\beta(E)$ itself vanishes, and $\Gamma$ is not unique.
Choosing $\Gamma$ requires the $\Z_4$ lift of $E$, and the choice has to follow the
background gauge transformations. The form language sees neither of these two points. 
To overcome the above limitation, we now turn to cochains.

\subsection{Relative toric-code wall}
\label{sec:bd-lift}

On cochains, the electric coupling of the wall needs a two-cochain $\Gamma$ on $N_3$ with
$\delta\Gamma=\beta(E)$. As mentioned in Section~\ref{sec:bd-forms}, such a $\Gamma$
always exists. It is however a choice. We will see that this choice cannot be made consistently
on $N_3$ alone. It comes from a membrane, a four-dimensional face of
the inflow region that ends on $N_3$. The membrane carries an action of the backgrounds
alone. The wall then exists relative to it \cite{Freed:2012bs}.

We keep the cochain conventions of Sections~\ref{sec:bulk} and~\ref{sec:unique}. The
triangulation of $M_4$ induces one on the boundary $N_3$, and $A$ and $B$ denote the
restrictions of $a$ and $b$. All coefficients are $i\pi$, and actions are understood modulo
$2\pi i$. The bulk action is $S_A$ \eqref{eq:Smin},
\begin{align}
S_M=i\pi\int_{M_4}\big[\,(\delta a+F)\cup b+a\cup\beta(E)\,\big]\,.
\label{eq:bd-liftB-SM}
\end{align}

Let us first understand the role of $\Gamma$. The electric background acts only
through the flux of the surface sector $\delta b=\beta(E)$ in the bulk. 
This flux has to be absorbed by $y$ on the wall. For this end, 
we need a two-cochain potential $\Gamma$ with $\delta\Gamma=\beta(E)$. 
The naive choice $\Gamma=\widetilde E/2$ cannot be a $\Z_2$ cochain, 
since it takes the values $0$ and $1/2$. 
A proper $\Gamma$ does exist on $N_3$, because the class of
$\beta(E)$ vanishes on a closed oriented three-manifold. One finds $\Gamma$ by solving $\delta\Gamma=\beta(E)$ globally on $N_3$, and it cannot be built
simplex by simplex from the nearby values of $E$. In this sense $\Gamma$ is not a local
function of $E$. It is also unique only up to a closed two-cochain.

Let us see what goes wrong if $\Gamma$ is chosen on $N_3$ alone. We keep the form-language
wall of \eqref{eq:fm-answer} and write its electric coupling on cochains as
$-i\pi\int_N x\cup(\delta y+\Gamma)$. Under the magnetic transformation $F\to F+\delta\nu$
together with $a\to a+\nu$ and $x\to x+\nu$ one finds
\begin{align}
\Delta_\nu\big(S_M+S_N\big)=i\pi\int_{M_4}\nu\cup\beta(E)+i\pi\int_{N_3}\nu\cup\Gamma\,.
\label{eq:bd-liftB-nuN}
\end{align}
The first term is the familiar anomalous phase. The second term depends on the backgrounds
alone. It is not the boundary value of any local five-dimensional action, since $\Gamma$ is
not a local function of $E$. The electric transformation is worse. Under the shift of the
lift $\widetilde E\to\widetilde E+2\lambda$ the cochain $\beta(E)$ moves by $\delta\lambda$.
The new $\Gamma$ must obey $\delta\Gamma'=\beta(E)+\delta\lambda$. This fixes
$\Gamma'=\Gamma+\lambda+t$ only up to a closed two-cochain $t$ on $N_3$. Together with
$b\to b+\lambda$ and $\chi\to \chi+\lambda$ one finds
\begin{align}
\Delta_\lambda\big(S_M+S_N\big)=i\pi\int_{M_4}F\cup\lambda-i\pi\int_N x\cup t\,.
\label{eq:bd-liftB-lamN}
\end{align}
The last term depends on the dynamical field $x$. We may set $t=0$ and adopt the rule $\Gamma\to\Gamma+\lambda$. 
The price is that a choice of $\Gamma$ on $N_3$ becomes an extra datum of the wall. 
The second term of \eqref{eq:bd-liftB-nuN} depends on this choice, and no local term on $N_3$ can remove it. 
In other words, $\Gamma$ selects a line bundle over the space of backgrounds. The corresponding partition function is a section of this bundle rather than a function.

The anomaly inflow picture makes this structure manifest in a rather elegant manner. 
The backgrounds already live on the five-manifold $X_5$ \eqref{eq:ir-inflow} whose boundary was $M_4$. Once $M_4$ itself has a boundary, $X_5$ requires a second face $W_4$ that closes it off,
\begin{align}
\partial X_5=M_4\cup_{N_3} W_4\,,\qquad \partial W_4=-N_3\,.
\label{eq:bd-liftB-corner}
\end{align}
We call $W_4$ the membrane. 
The variation of the inflow action now has terms on $W_4$ as well as
on $M_4$. This suggests that $\Gamma$ should come from the membrane. We therefore take the
wall and membrane actions
\begin{align}
S_N&=i\pi\int_{N_3} (A-x)\cup \chi-i\pi\int_{N_3} x\cup(\delta y+\Gamma)+i\pi\int_{N_3} F\cup y\,,
\label{eq:bd-liftB-SN}
\\
S_W&=i\pi\int_{W_4} F\cup\widehat\Gamma\,,
\label{eq:bd-liftB-SW}
\end{align}
where $\widehat\Gamma$ is a two-cochain on $W_4$ that restricts to $\Gamma$ on $N_3$,
\begin{align}
\delta\widehat\Gamma=\beta(E)|_{W_4}\,,\qquad \Gamma=\widehat\Gamma|_{N_3}\,.
\label{eq:bd-liftB-Gamma}
\end{align}

In the wall action \eqref{eq:bd-liftB-SN}, 
the first term glues the wall to the bulk, and the Lagrange multiplier $\chi$ plays
the same role as in Section~\ref{sec:bd-forms}. 
The second term is the toric-code coupling of $x$ and $y$, twisted by the electric background through $\Gamma$. 
The third term is the magnetic coupling. 
On the other hand, the membrane action \eqref{eq:bd-liftB-SW} depends on the backgrounds only. 
We assume here that the class of $\beta(E)$ vanishes on $W_4$ for $\widehat\Gamma$ to exist. It is an assumption about the membrane and not about $N_3$. 
The gauge transformations are those of Section~\ref{sec:bd-forms}, now written on cochains, 
\begin{align}
\begin{aligned}
a&\to a+\delta\alpha\,, &\qquad x&\to x+\delta\alpha\,,
\\
b&\to b+\delta\Lambda\,, &\qquad y&\to y+\Lambda\,, &\qquad \chi&\to\chi+\delta\Lambda\,.
\end{aligned}
\label{eq:bd-liftB-gauge}
\end{align}
They come together with the background transformations. In each line below, the shift of a
background on the left is accompanied by the shifts of the fields on the right,
\begin{align}
\begin{aligned}
F&\to F+\delta\nu\,, &\qquad
&a\to a+\nu\,,\quad x\to x+\nu\,,
\\
\widetilde E&\to\widetilde E+\delta\widetilde\mu+2\lambda\,, &\qquad
&b\to b+\lambda\,,\quad \chi\to\chi+\lambda\,,\quad \widehat\Gamma\to\widehat\Gamma+\lambda\,.
\end{aligned}
\label{eq:bd-liftB-backgauge}
\end{align}
Note that the membrane now fixes how $\Gamma$ moves. It shifts by exactly $\lambda$. A
further shift of $\widehat\Gamma$ by a closed two-cochain on $W_4$ is not a gauge
transformation. We interpret it rather as a change of the choice of $\hat \Gamma$ on the membrane.
We will discuss it at the end of this subsection. 

Let us check that these actions reproduce the anomaly. Under the magnetic transformation,
the variation of the membrane action is
\begin{align}
\Delta_\nu S_W=i\pi\int_{N_3}\nu\cup\Gamma+i\pi\int_{W_4}\nu\cup\beta(E)\,.
\end{align}
The first term precisely cancels the unwanted term in \eqref{eq:bd-liftB-nuN}. 
The total variation becomes
\begin{align}
\Delta_\nu\big(S_M+S_N+S_W\big)=i\pi\int_{M_4}\nu\cup\beta(E)+i\pi\int_{W_4}\nu\cup\beta(E)\,.
\end{align}
This is exactly the variation of the inflow action on $\partial X_5=M_4\cup_{N_3}W_4$. Under
the electric transformation, $\Gamma$ shifts by $\lambda$ with $t=0$ in
\eqref{eq:bd-liftB-lamN}. The unwanted dynamical term in \eqref{eq:bd-liftB-lamN} disappears. The total variation then becomes 
\begin{align}
\Delta_\lambda\big(S_M+S_N+S_W\big)=i\pi\int_{M_4}F\cup\lambda+i\pi\int_{W_4}F\cup\lambda\,.
\end{align}
This is again the variation of the inflow action on $\partial X_5$. Hence, the total system is free from the anomaly. 
The dynamical zero-form and one-form transformations cancel off-shell as in Section~\ref{sec:bd-forms}. We note that moving $\widehat\Gamma\to\widehat\Gamma+\delta\widehat\varphi$ together with $y\to y+\widehat\varphi|_{N_3}$ is a gauge redundancy, as for $\CC_E(y)$ in \eqref{eq:fm-CE}.

Finally, we notice that the partition function depends on the choice of membrane. 
Two different choices of $\hat \Gamma$ on $W_4$ obeying \eqref{eq:bd-liftB-Gamma} are related by a shift by a closed
two-cochain $\widehat t$.
Under $\widehat\Gamma\to\widehat\Gamma+\widehat t$, the total action shifts by 
\begin{align}
\Delta_{\hat t} \big(S_M+S_N+S_W\big) = i\pi\int_{W_4}F\cup\widehat t-i\pi\int_{N_3}x\cup t\,,
\label{eq:bd-liftB-tchange}
\end{align}
where $t=\widehat t|_{N_3}$. 
This is the unwanted dynamical term in \eqref{eq:bd-liftB-lamN}, now paired with a membrane
term. The shift is invariant under the zero-form transformation of $x$. 
Due to the constraint $\delta x=F$, the solutions for $x$ are labeled by their holonomies on
$N_3$. Let us pick a solution $x_0$ that extends into the membrane as a field $\widehat x_0$
with $\delta\widehat x_0=F$, which we assume to exist. For $x=x_0$ the two terms in \eqref{eq:bd-liftB-tchange} cancel by
Stokes' theorem. A general solution is $x=x_0+h$ with a closed one-cochain $h$ on $N_3$. 
\eqref{eq:bd-liftB-tchange} then reduces to $-i\pi\int_{N_3}h\cup t$. Hence, each holonomy
sector is weighted by the sign factor,
\begin{align}
    (-1)^{\int_{N_3}h\cup t}\,.
\end{align}
Since an exact $\widehat t$ is a redundancy,
only the class of $\widehat t$ matters. Different classes weight the holonomy sectors of $x$ by different signs, which is analogous to a discrete theta angle. The partition function is therefore not a function of $E$ and $F$ alone. It depends on the choice of membrane, and the wall exists only relative to it.

\subsection{Ising$^\ast$ critical boundary}
\label{sec:bd-interp}

Here we set $E=F=0$ and connect the toric-code wall to the $e$-condensed boundary of
Section~\ref{sec:bd-forms} by a family of boundary theories with one real parameter $g$. The wall sits at one end of the family and the $e$-condensed boundary at the other. On a regular boundary lattice the transition between them is a continuous Ising$^\ast$ transition in the thermodynamic limit, and it requires exactly one tuning parameter.

\begin{figure}[t!]
\centering
\begin{tikzpicture}[scale=1.15,
  primal/.style={line width=0.5pt, black!75},
  dual/.style={line width=0.5pt, blue!60!black, dashed},
  hiA/.style={line width=2pt, red!70!black},
  hiB/.style={line width=2pt, blue!70!black}]
  \fill[pattern={Lines[angle=45, distance=4pt, line width=0.6pt]}, pattern color=black!35] (0,0) rectangle (5,0.5);
  \foreach \i in {0,...,5} \draw[primal] (\i,0) -- (\i,3);
  \foreach \j in {0,...,3} \draw[primal] (0,\j) -- (5,\j);
  \foreach \i in {0,...,4} \draw[dual] (\i+0.5,0) -- (\i+0.5,3);
  \foreach \j in {0,...,2} \draw[dual] (0,\j+0.5) -- (5,\j+0.5);
  \draw[line width=1.2pt] (0,0) -- (5,0);
  \draw[hiA] (3,1) -- (3,2);
  \draw[hiB] (2.5,1.5) -- (3.5,1.5);
  \fill (3,1.5) circle (1.6pt);
  \node[text=red!70!black, fill=white, inner sep=1pt, left] at (2.94,1.8) {$a$};
  \node[text=blue!70!black, fill=white, inner sep=1pt, below] at (3.28,1.43) {$b$};
  \draw[hiA] (1,0) -- (2,0);
  \draw[hiB] (1.5,0) -- (1.5,0.5);
  \fill (1.5,0) circle (1.6pt);
  \node[text=red!70!black, below] at (1.5,0) {$x=A$};
  \node[text=blue!70!black, fill=white, inner sep=1pt, left] at (1.44,0.27) {$\chi$};
  \node[right] at (5.1,0) {$N_3$};
  \node[right] at (5.1,1.5) {$M_4$};
  \node[fill=white, inner sep=1.5pt, text=black!70] at (4.25,0.25) {\small collar};
\end{tikzpicture}
\caption{A two-dimensional cartoon of the cell structure used in this subsection. Solid lines form the lattice and dashed lines the dual lattice. Each cell of the lattice meets exactly one dual cell of complementary dimension, as for the edge $a$ and the dual cell $b$ in the bulk, and for the boundary edge $x=A$ and the dual cell $\chi$ in the collar. In the actual setup the bulk is four-dimensional and $b$ and $\chi$ live on dual two-cells.}
\label{fig:dualcell}
\end{figure}
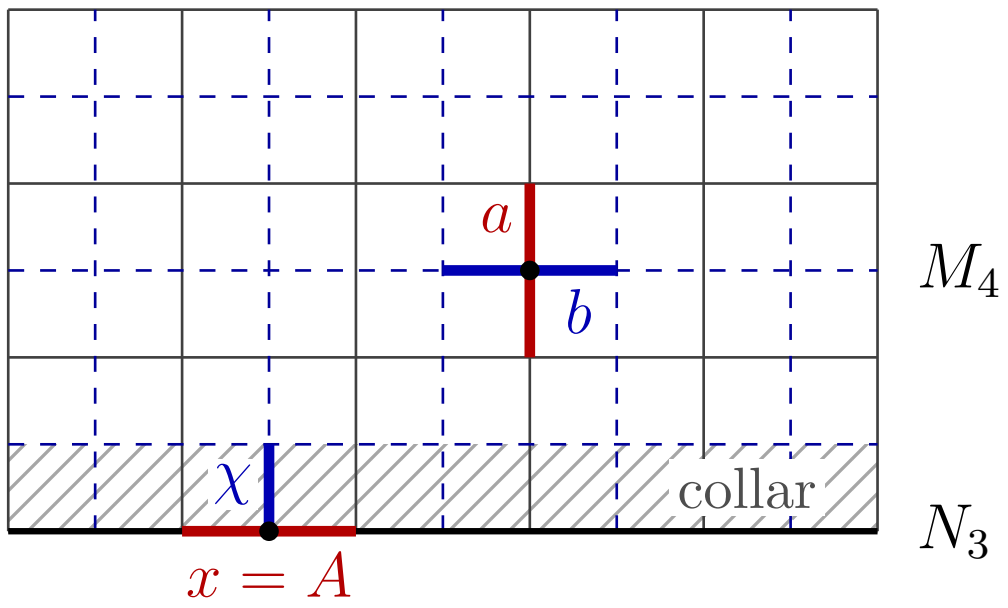
We first have to describe where each field lives. 
On a single triangulation the cup product does not pair cochains one to one. 
Some configurations of $a$ are invisible to every $b$. In other words, the
sum over a Lagrange multiplier does not necessarily impose its constraint everywhere. Following the standard approach in lattice gauge theory, we avoid this issue by working with a lattice and its dual, as in Kitaev’s toric code \cite{Kitaev:1997wr}. 
The fields $a$ and $x$ live on edges of the lattice. The Lagrange multipliers $b$ and $\chi$ live on two-cells of the dual lattice, and $y$ lives on dual edges of $N_3$. Each cell of the lattice then meets exactly one dual cell of complementary dimension, and every bilinear term $\int u\cup v$ below counts these intersections. 

The lattice underlies everything below. However we will rarely need it explicitly. We use a continuum-like notation for cochains and their pairings in what follows,  and return to the cell structure only where it does matter.

At $E=0$ we may also take $\widehat\Gamma=0$, and the membrane plays no role. 
The bulk action and the wall action of Section~\ref{sec:bd-lift} then reduce to
\begin{align}
S_M&=i\pi\int_{M_4}\delta a\cup b\,,
\label{bduv:bulk}
\\
S_N&=i\pi\int_{N_3}(A-x)\cup \chi-i\pi\int_{N_3}x\cup\delta y\,.
\label{bduv:wall}
\end{align}
The sum over $b$ imposes $\delta a=0$, and the sum over $\chi$ imposes 
\begin{align}
    A = x\,, 
    \label{bduv:glue}
\end{align}
which glues the wall field $x$ to the bulk gauge field restricted on the wall.  
What remains on the wall is the cochain toric code $-i\pi\int_{N_3} x \cup \delta y$ whose line operators are
\begin{align}
e(\gamma_e)=(-1)^{\oint_{\gamma_e}x}\,,\qquad
m(\gamma_m)=(-1)^{\oint_{\gamma_m}y}\,,\qquad
f=e\,m\,.
\label{bduv:em}
\end{align}
Here $\gamma_{e,m}$ are closed curves in $N_3$.
The gluing $A=x$ identifies $e(\gamma_e)$ with the bulk line $W$ pushed onto the boundary. The line $m(\gamma_m)$ is however different. Under the one-form transformation $b\to b+\delta\Lambda$, the various fields on the wall shift as 
\begin{align}
    y\to y+\lambda\,, \quad \chi \to \chi+\delta\lambda\,,
\label{bduv:1formgaugetransf}
\end{align}
where $\lambda=\Lambda|_{N_3}$. It implies that the line $m(\gamma_m)$ alone is not a genuine operator of the coupled system. It needs a bulk surface attached to it. 

On the other hand, the $e$-condensed boundary is an elementary gapped boundary of \eqref{bduv:bulk} on which $A=0$ up to gauge. As demonstrated in Section~\ref{sec:bd-forms}, the bulk line $W$ \eqref{eq:ir-op} can end on the identity operator while $U$ cannot terminate at all. No boundary topological order remains. 

To interpolate between the two boundaries, we introduce an Ising spin $\tau_v\in\Z_2$ on each lattice site $v$ of $N_3$. $\tau$ carries unit charge under the boundary gauge field $x$. Nothing else is added. 
The spin flip $\tau\to \tau+1$ is therefore not a symmetry of the boundary. 
The partition function is
\begin{align}
Z_g=\sum_{a,b,x,y,\chi,\tau}\exp\big(S_M+S_N\big)\,
\exp\Big[\,\kappa(g)\sum_{[uv]\in N_3^{(1)}} \left[ (-1)^{\tau_u+x_{uv}+\tau_v}-1 \right]\Big]
\label{bduv:action}
\end{align}
up to a $g$-independent normalization. 
Here $N_3^{(1)}$ is the set of links of the lattice on $N_3$, and $x_{uv}$ is the value of $x$ on the link $[uv]$. The last factor is the familiar gauge-invariant hopping term of a $\Z_2$ Higgs field \cite{Fradkin:1978dv}. Its strength $\kappa(g)=e^{g}$ is positive for every real $g$, so the hopping term is ferromagnetic throughout the family. The theory is invariant under the $\Z_2$ gauge transformation, 
\begin{align}
a\to a+\delta\alpha\,,\qquad
x\to x+\delta\big(\alpha|_{N_3}\big)\,,\qquad
\tau\to\tau+\alpha|_{N_3}\,,
\label{bduv:gauge}
\end{align}
with $\alpha$ a zero-cochain on $M_4$. Since $\delta\alpha([uv])=\alpha_u+\alpha_v$, the exponent of each hopping term shifts as 
\begin{equation}
\tau_u + x_{uv} + \tau_v \;\longrightarrow\; \tau_u + x_{uv} + \tau_v + 2\alpha_u + 2\alpha_v \,,
\label{bduv:shift}
\end{equation}
and is invariant modulo two. 

Note that the Gauss law at a boundary site involves not only the boundary links but also the bulk links of $a$ ending on that site. 
The theory \eqref{bduv:action} is therefore not an intrinsic $2{+}1$-dimensional $\Z_2$ gauge-Higgs model. In such a model the boundary gauge field could carry $\Z_2$ fluxes with no bulk magnetic surface attached. Since the sum over $b$ imposes $\delta a=0$, $x=A$ carries no flux in the absence of insertions.

We now verify that the family \eqref{bduv:action} interpolates between the toric-code wall at $g\to-\infty$ and the $e$-condensed boundary at $g\to+\infty$, with no further couplin g to adjust. Let us begin with the limit $g\to-\infty$ where the hopping term drops out. The sum over $\tau$ then gives an overall constant. 
What remains is exactly $S_M+S_N$. The boundary at $g\to-\infty$ is therefore the toric-code wall with $e$ and $m$ \eqref{bduv:em}. As mentioned above, $e(\gamma_e)$ 
can be identified as $W(\gamma_e)$ pushed onto the boundary. We already argued that the line $m(\gamma_m)$ demands a bulk surface attached to it due to the gauge invariance. In fact, the gauge-invariant operator is the magnetic surface that ends on the wall along $m(\gamma_m)$,
\begin{align}
\widehat U(\Sigma)=(-1)^{\int_\Sigma b+\oint_{\partial\Sigma}y}\,,
\label{bduv:dressedU}
\end{align}
where $\Sigma$ is a surface whose boundary curve $\partial \Sigma=\gamma_m$ lies in $N_3$. Under the one-form transformation \eqref{bduv:1formgaugetransf}, 
one can see that the dressed surface \eqref{bduv:dressedU} is invariant. 
When $\partial\Sigma$ links $e$ once in $N_3$, $\widehat U$ gives the very sign $-1$. This is the braiding of $e$ and $m$ on the toric-code wall. It is the boundary image of the linking of $W$ and $U$ in the bulk.

For $g\to+\infty$ one has $\kappa\to\infty$, and the hopping weight imposes
\begin{align}
x=\delta\tau\,.
\label{bduv:higgs}
\end{align}
The gluing then gives $A=\delta\tau$. 
Using the residual transformation \eqref{bduv:gauge} with $\alpha|_{N_3} = \tau$, one reaches the unitary gauge $\tau = 0$, namely $A = 0$. This is the Dirichlet condition for $a$, that is, $e$-condensed boundary condition.

Let us take the thermodynamic limit on a regular boundary lattice of fixed topology. Without operator insertions the sums over $b$ and $\chi$ impose $\delta a=0$ and $x=A$. On any contractible region of $N_3$, we may therefore write $A=x=\delta\eta$ with $\eta$ a $\Z_2$ zero-cochain. In terms of
\begin{align}
\phi_v=(-1)^{\tau_v+\eta_v}\in\{+1,-1\}
\label{bduv:phidef}
\end{align}
the hopping weight becomes  
\begin{align}
\exp\Big[\,\kappa\sum_{[uv]\in N_3^{(1)}} \left[ \phi_u\phi_v - 1 \right]\,\Big]\,.
\label{bduv:isingweight}
\end{align}
The remaining topological factors do not depend on the Ising spins. This is the
nearest-neighbor ferromagnetic Ising model in three dimensions. Its transition is
continuous and occurs at $g_c=\log\kappa_c$, where $\kappa_c$ is the critical coupling on the chosen lattice \cite{Pelissetto:2000ek}. 

Let us see how the two phases of \eqref{bduv:isingweight} match the two ends of the family . 
We first notice that a link with $\phi_u\phi_v=-1$ costs the energy $2\kappa$ 
relative to an aligned link. 
As $g\to+\infty$ this cost diverges and all the spins should be aligned.  One has therefore $\phi=1$, namely $\tau=\eta$ and $x=\delta\tau$ \eqref{bduv:higgs}. 
This is nothing but the Higgs mechanism where $\tau$ is the Higgs field and $x$ takes the standard St\"uckelberg form. Since the line $W$ can now end on the boundary, the boundary is the $e$-condensed boundary. The spins remain ordered for every $g>g_c$, and the boundary flows
to the same one. On the other hand, the spins are completely disordered for $g\to -\infty$ and the $\Z_2$ gauge symmetry is not Higgsed. Thus, the boundary becomes the toric code wall.  
Since the spins remain disordered for every $g<g_c$, the boundary is expected to flow
to the same wall.

Note that $\eta$ is defined only up to $\eta\to\eta+1$, which sends $\phi\to-\phi$. This is a residual gauge identification and not a global symmetry. The genuine local operators at $g_c$ are therefore the Ising-even ones. The same gauging also shows up globally. If $A$ has holonomy $-1$ around a non-contractible cycle of $N_3$, the field $\eta$ cannot be chosen globally and $\phi$ obeys antiperiodic boundary conditions along that cycle. Gauging the Ising $\Z_2$ on $N_3$ alone would sum over all such twists. Here only the twists that extend to flat connections on $M_4$ appear, so the boundary theory is defined together with the bulk. This restriction does not affect the local critical behavior. We call the resulting critical theory Ising$^\ast$ \cite{Schuler:2016kuw}.

Apart from the identity, the only relevant Ising-even scalar primary is the thermal operator $\epsilon$ with
\begin{equation}
\Delta_\epsilon \;=\; 1.412625(10)\,.
\label{bduv:deltaeps}
\end{equation}
The next even scalar of $\Delta \simeq 3.83$ is irrelevant \cite{Kos:2016ysd,Simmons-Duffin:2016wlq}. The $\mathbb{Z}_2$ odd spin field $\sigma$ of $\Delta \simeq 0.5181489(10)$ could be relevant, but it is not a genuine local boundary operator in the Ising$^\ast$ model. It survives only at the end of a bulk line $W$ and can not appear as a local perturbation $h\sigma$ (the spin-magnetic field coupling).  

The critical point, Ising$^\ast$ therefore has a single relevant direction, and varying the only tuning parameter $g$ moves the boundary along it. 

Motivated by the recent work \cite{Dumitrescu:2026vre}, one might hope to treat the magnetic side in the same way. One would add a second Ising variable $\tau'_v$ on each dual vertex of $N_3$ and a hopping term
$(-1)^{\tau'_u+y_{uv}+\tau'_v}$ on each dual edge $[uv]$. This does not work. The one-form transformation shifts $y$ by an arbitrary dual one-cochain $\lambda$, while a shift of $\tau'$ can cancel only an exact one. The magnetic hopping term is therefore not gauge invariant. The asymmetry between the two sides comes from the one-form transformation of the separate field $y$ of Section~\ref{sec:bd-lift}. Moreover, the above construction is restricted to $E=F=0$, and it does not specify a family at nonzero backgrounds. We leave their constructions as a future work.

\section*{Acknowledgments}
We thank Aleksey Cherman, Masazumi Honda, Erich Poppitz, Shu-Heng Shao, Piljin Yi for helpful discussions. J.~Chen is supported by the Fujian Provincial Natural Science Foundation of China (No.2025J01004), and the National Natural Science Foundation of China (Grants No.12247103). Z.~Duan is supported by a startup grant from SIMIS. Q.~Jia is supported by National Research Foundation of Korea (NRF) Grant No. RS-2024-00405629 and Jang Young-Sil Fellow Program at KAIST. S.~Lee is supported by KIAS Grants PG056502. We acknowledge the use of generative AI for checking the claims and improvement of the draft, and take the full responsibility for the contents of the paper.

\appendix
\addtocontents{toc}{\protect\setcounter{tocdepth}{1}}

\section{Details of the Uniqueness Analysis}
\label{app:cochain}

Here we collect the details behind Section~\ref{sec:unique}. Throughout this appendix the partition functions are understood as in Section~\ref{sec:bd-interp}. On a single triangulation the cup product does not pair cochains one to one, so a literal sum over $b$ does not impose $\delta a=G$ on every simplex, and similarly for $a$. Placing $a$ on the lattice and $b$ on the dual lattice removes this problem. Equivalently, one may sum only over the solutions of the constraints such as $\delta a=G$, and this is how the numerical checks below were carried out.

We first explain the reduction of the linear class and of its anomaly. We then discuss the invertible factor $T^F$, the magnetic surface of the model $B$, and the checks beyond the linear class. Several relations below were confirmed numerically on a few triangulations. All such computations are exact over $\Z_2$, or over the integers where lifts are required.

\subsection{Proof of the identities}\label{sec:proof}
We will consider the proof of the following identities
\begin{align}
\int_Y x\cup\beta(y) = \int_Y y\cup\beta(x)\,,
\quad
\int_Y x\cup\beta(x) = \int_Y w_2\cup\beta(x)\,, \quad
\int_Y\beta(y_4) = 0\,,
\label{App:eq:un-rel}
\end{align}
where $Y$ is an closed, oriented $5$-manifold. Here $x,y\in Z^2(Y;\mathbb{Z}_2),y_4 \in Z^4(Y;\mathbb{Z}_2)$, and all identities take values in $\mathbb{Z}_2$.

We first consider the third one. Choose a $\mathbb{Z}_4$ lift $\tilde{y}_4 \in C_4(Y,\mathbb{Z}_4)$ of $y_4$. Since $y_4$ is a cocycle valued in $\mathbb{Z}_2$, $\delta \widetilde{y}_4$ takes values in $\{0,2\} \in \mathbb{Z}_4$. By definition, we have
    \begin{equation}
        \beta(y) = \left[\frac{\delta \tilde{y}}{2}\right] \in H^5(Y;\mathbb{Z}_2)\,,
    \end{equation}
which is independent on the choice of the lift $\tilde{y}$. Then by Stokes' theorem, we have immediately
    \begin{equation}
        \int_Y \beta(y_4) = \int_{Y} \frac{\delta \tilde{y}}{2} = 0\,,
    \end{equation}
for any closed manifold $Y$.

We then move to the first identity. Choose the lifts $\widetilde{x},\widetilde{y}\in C^2(Y,\mathbb{Z}_4)$ of $x$ and $y$, their cup product $\widetilde{x}\cup \widetilde{y}$ is then a lift of the four-cocycle $x\cup y$, and the cochain Leibniz rule gives
    \begin{equation}
        \delta(\widetilde{x}\cup\widetilde{y})
    = \delta\widetilde{x}\cup\widetilde{y}
       +\widetilde{x}\cup\delta\widetilde{y}\,.
    \end{equation}
Divide both side by $2$ and taking the cohomology classes, we obtain
    \begin{equation}
        \beta(x\cup y) = \beta(x) \cup y+ x \cup \beta(y)\,.
    \end{equation}
Integrate both side $Y$ gives
    \begin{equation}
        \int_Y  \left(\beta(x) \cup y+ x \cup \beta(y) \right) = \int \beta(x\cup y)=0\,,
    \end{equation}
where we used the third identity. For a closed manifold $Y$ we have
    \begin{equation}
        \int_Y \beta(x) \cup y = \int_Y y \cup \beta(x)\,,
    \end{equation}
for closed 2-cycle $\beta(x)$ and $y$, which gives the second identity.

Finally, we prove the second identity. Choose an integer-valued 2-cochain $X\in C^2(Y,\mathbb{Z})$ which is a lift of $x\in Z^2(Y,\mathbb{Z}_2)$, we have $\delta X=2H$ where $H\in Z^3(Y,\mathbb{Z})$. Consider the integer-valued four-cochain
    \begin{equation}
        P_x = X\cup X+X\cup_1 \delta X\,,
    \end{equation}
whose reduction modulo four gives the Pontryagin square of $x$. To see $P_x \in Z^4(Y,\mathbb{Z}_4)$, using 
    \begin{equation}
        \delta(X\cup_1\delta X)
    =X\cup\delta X-\delta X\cup X+\delta X\cup_1\delta X\,,
    \end{equation}
one has
\begin{equation}
    \delta P_X =2X\cup\delta X+\delta X\cup_1\delta X =4\bigl(X\cup H+H\cup_1 H\bigr)\,.
\end{equation}
Integrate both side on $Y$ gives
    \begin{equation}
        \int_Y (X\cup H+H\cup_1 H)=0\,,
    \end{equation}
in $\mathbb{Z}$ coefficient, and the reduction modulo $2$ gives
    \begin{equation}
        \int_Y x \cup \beta(x) = \int \beta(x)\cup_1 \beta(x)\,.
    \end{equation}
Using the Wu formula on the closed five manifold $Y$ gives
    \begin{equation}
        \int \beta(x)\cup_1 \beta(x) = \int_Y v_2 \cup \beta(x)\,,
    \end{equation}
where $v_2 = w_2+w_1^2$ is the second Wu class, and $w_1=0$ since $Y$ is oriented. Therefore we have proved the second identity.

\subsection{The linear class}
\label{app:linear}

The couplings $G$ and $K$ in \eqref{eq:un-linclass} have to be local functions of the
backgrounds $E$, $F$ and $w_2$. Up to field redefinitions and background counterterms, the only such closed couplings of degree two are $E$, $F$ and $w_2$ themselves, and those of degree three are their Bocksteins.

Let us next explain the relations \eqref{eq:un-rel} on a closed oriented five-manifold $Y$. The third relation is $\int_Y\beta(y_4)=\tfrac12\int_Y\delta\widetilde y_4=0$. Applying it to $x\cup y$ gives the first relation, since $\beta$ obeys the Leibniz rule $\beta(x\cup y)=\beta(x)\cup y+x\cup\beta(y)$. For the second relation,  we use the Wu formula
\begin{align}
\int_Y z\cupone z=\int_Y w_2\cup z\,,
\label{eq:app-wu}
\end{align}
valid for any three-cocycle $z$ on $Y$. One also has
$\int_Y x\cup\beta(x)=\int_Y\beta(x)\cupone\beta(x)$, which follows from the Pontryagin square of $x$ \cite{Wan:2018bns}. Taking $z=\beta(x)$ in \eqref{eq:app-wu} then leads to the second relation. 

The inflow density $G\cup K$ contains nine products,
\begin{align}
\begin{split}
G\cup K &= \sigma_E\,F\cup\beta(E)+\sigma_F\,F\cup\beta(F)+\sigma_w\,F\cup\beta(w_2)
\\
&\quad+\epsilon\,\big(\sigma_E\,E\cup\beta(E)+\sigma_F\,E\cup\beta(F)
+\sigma_w\,E\cup\beta(w_2)\big)
\\
&\quad+\rho\,\big(\sigma_E\,w_2\cup\beta(E)+\sigma_F\,w_2\cup\beta(F)
+\sigma_w\,w_2\cup\beta(w_2)\big)\,.
\end{split}
\label{eq:app-nine}
\end{align}
By \eqref{eq:un-rel} the two products $F\cup\beta(E)$ and $E\cup\beta(F)$ give $I_{FE}$. 
The products $F\cup\beta(F)$, $F\cup\beta(w_2)$ and $w_2\cup\beta(F)$ give $I_{FF}$. Likewise $E\cup\beta(E)$, $E\cup\beta(w_2)$ and $w_2\cup\beta(E)$ give $I_{EE}$. Collecting the coefficients, one can obtain \eqref{eq:un-coeffs}. 

On the mapping torus $\mathcal T$ of complex
conjugation on $\mathbb{CP}^2$ one has $H^2(\mathcal T,\Z_2)=\{0,u\}$ and $w_2=u$
\cite{Wang:2018qoy}. For $(E,F)=(0,0)$, $(u,0)$, $(0,u)$ and $(u,u)$ we find
\begin{align}
\begin{split}
I_{EE}&=(0,1,0,1)\,,\qquad I_{FF}=(0,0,1,1)\,,
\\
I_{FE}&=(0,0,0,1)\,,\qquad I_{ww}=(1,1,1,1)\,.
\end{split}
\label{eq:app-torus}
\end{align}
The four functionals are therefore independent.

\subsection{Invertible factors}
\label{app:TD}

The density of $T^F$ in \eqref{eq:un-stack} integrates to zero on any closed oriented
five-manifold. The first relation of \eqref{eq:un-rel} turns $\int_Y F\cup\beta(w_2)$ into $\int_Y w_2\cup\beta(F)$, and the second turns it into $\int_Y F\cup\beta(F)$. The density of $T^E$ in \eqref{eq:un-stack2} vanishes by the second relation alone. The two factors $T^F$ and $T^E$ thus do not depend on the choice of $X_5$. 
We tested the relation $Z_B=T^F Z_A$ on $X_5=\mathbb{CP}^2_9\times[0,1]$, where $\mathbb{CP}^2_9$ denotes the nine-vertex triangulation of $\mathbb{CP}^2$. It held for every exact $F$ we considered.

Let us now explain why no local counterterm reproduces the phase
$(-1)^{\Theta_B(F)}$ of \eqref{eq:un-ratio}. On a triangulation a local
counterterm assigns to each four-simplex a phase that depends only on the
backgrounds on that simplex. Since the backgrounds are $\Z_2$ cochains, these
phases are specified by finitely many unknowns. If such a counterterm
reproduced $(-1)^{\Theta_B(F)}$, the unknowns would solve a set of linear
equations, one for each background. This would be true on any triangulation.
We however find that the equations have no solution on the boundary of the
five-simplex. No local counterterm thus reproduces this phase. 

As an illustration, let us describe the computation in more detail. 
We take $M_4=S^4$ where $w_2=0$, and set $E=0$ for simplicity. 
The phase is then $(-1)^{\Theta_B(F)}=(-1)^{\int_{Y_5}F\cup\beta(F)}$ with $\partial Y_5=M_4$. On a triangulation of $M_4$, a local counterterm takes the form 
\begin{align}
    S_{\rm ct}[F] = \sum_{\sigma}\epsilon_{\sigma}\,f(F|_{\sigma}) \mod 1\,.
\end{align}
Here $\sigma$ runs over the four-simplices and $\epsilon_\sigma=\pm1$ is the orientation sign. 
The function $f$ is unknown and depends only on the configurations
of $F$ on $\sigma$. 
Since a four-simplex has ten triangles, one can label the configuration $F|_\sigma$ by a $\Z_2$-valued vector $\vec c$ with ten components. 
Because $F$ is closed, one can argue that there are $64$ vectors $\vec c_i$ $(i=1,2,\dots,64)$ describing inequivalent background configurations.

For a given $F$ on $M_4$, we collect the four-simplices on which $F|_\sigma=\vec c_i$ and count them with their orientation signs. 
This gives an integer $A[F,\vec c_i]$. 
The counterterm then becomes
\begin{align}
  S_{\rm ct}[F] = \sum_{i=1}^{64} A[F,\vec c_i]\, f(\vec c_i) .
\end{align}
The $64$ values $f(\vec c_i)$ are the unknowns. The counterterm should reproduce
the phase for every closed $F$ on $M_4$. Writing $b(F)\in\{0,1\}$ for
$\Theta_B(F)$ mod 2, we thus need
\begin{align}
  \sum_{i=1}^{64} A[F,\vec c_i]\, f(\vec c_i) = \frac12\, b(F) \mod 1
  \qquad \text{for all closed } F .
  \label{eq:ct-system}
\end{align}
This is a finite system of linear equations. A local counterterm exists only if it has a solution.

The simplest triangulation of $S^4$ is the boundary of the five-simplex
$\Delta^5$. It consists of the six facets $\partial_i\Delta^5$ with
$\epsilon=(-1)^i$ and carries $1024$ different closed $\Z_2$ cochains $F$. Here $b(F)=\big(F\cup\beta(F)\big)(\Delta^5)$. Gaussian elimination over the integers shows that \eqref{eq:ct-system} has no solution for $f(\vec c_i)$. Since a local counterterm must work on every triangulation, this single counter example is sufficient to conclude that the phase $(-1)^{\Theta_B(F)}$ thus cannot be absorbed into a local counterterm on $M_4$.

As a check of the method, we note that the same equations do have a solution for the Pontryagin square counterterm of $F$. For instance, let us consider a different five-dimensional term $b=F\cup\beta(F)+\beta(F)\cup_1\beta(F)$. One can now find the expected solution $f=\hat{\mathcal P}(F)/8$.

\subsection{Magnetic surface of the model $B$}
\label{app:surface}

Here we derive the dressing \eqref{eq:un-dress}. In the model $A$, the coupling of $a$ does not involve $F$. The bare surface is then a shift of the background to $F_t=F+\hat\Sigma$. In the
model $B$ the coupling of $a$ contains $\beta(F)$, and one needs the identity 
\begin{align}
\beta(F)+\beta(\hat\Sigma)=\beta(F_t)+\delta\big(F\cdot\hat\Sigma\big)\,,
\label{eq:app-carry}
\end{align}
which follows from the lifts with values $0$ and $1$. 
Here $F\cdot\hat\Sigma$ is the simplexwise product of two cochains $F$ and $\hat\Sigma$.
Using $\delta a=F_t$ one finds
\begin{align}
\begin{split}
\int_{M_4}a\cup\beta(F)
=\int_{M_4}a\cup\beta(F_t)+\int_{M_4}a\cup\beta(\hat\Sigma)
+\int_{M_4}F_t\cup\big(F\cdot\hat\Sigma\big)\,.
\end{split}
\label{eq:app-Bsurf}
\end{align}
The first term is the coupling of the model $B$ at the background $F_t$. The second term is a
Wilson line along the curve dual to $\beta(\hat\Sigma)$, and the last term is a background
phase. The dressing \eqref{eq:un-dress} removes these two terms, and \eqref{eq:un-dressed}
follows from \eqref{eq:un-ratio} at the background $F_t$.

The example in Section~\ref{sec:un-B} is a direct consequence. On $\RP^3\times S^1$ the surface
$\RP^2\times{\rm pt}$ is dual to $u\cup v$, and its Bockstein $u^2\cup v$ is nonzero. With
$F=\hat\Sigma=u\cup v$ and $E=w_2=0$ the extra Wilson line has holonomy $-1$ in half of the
flat sectors of $a$. The sum therefore gives $Z_B=0$, while all sectors contribute equally to
$Z_A$.

\subsection{Checks beyond the linear class}
\label{app:search}

On a single triangulation the cup product does not pair cochains one to one. A literal sum over
$a$ and $b$ therefore does not impose $\delta a=G$ and $\delta b=K$ on every simplex. In the
checks we sum instead over the solutions of these constraints. This is what one obtains from the
lattice and the dual lattice of Section~\ref{sec:bd-interp} after integrating out the Lagrange
multiplier. For the linear class the two prescriptions agree.

We used the boundary of the five-simplex, $\mathbb{CP}^2_9$ and a triangulation of
$\RP^3\times S^1$, together with $\mathcal T$ for the anomaly. The deformations are built from
at most three factors among $a$, $b$, their coboundaries, the backgrounds and their Bocksteins.
At least two factors depend on the dynamical fields. Up to trivial terms there are $141$ such
classes. Of these, $80$ involve only $a$ or only $b$, and we checked their gauge invariance,
their anomaly on $\mathcal T$ and their partition functions against $S_A$.

The terms in $b$ alone give the model $B^\ast$ of \eqref{eq:un-Bstar}. Let us explain how its
additional term can be understood as a phase of the backgrounds. 
On the constraint $\delta b=\beta(E)$, every $b$ takes the form $b=b_0+z$, where $b_0$ is one solution of $\delta b_0=\beta(E)$ and $z$ is closed. 
When $b_0$ is replaced by $b_0+z$, the added term in \eqref{eq:app-Bstar} shifts by
\begin{align}
\int_{M_4}\big(z\cup z+z\cup w_2\big)+\int_{M_4}\delta\big(z\cupone b_0\big)\,.
\label{eq:app-Bstar}
\end{align}
Here the cross terms of $b\cup b$ and $b\cupone\delta b$ combine into the last coboundary,
which integrates to zero. The first integral vanishes as well. For closed $z$ the Wu formula
gives $\int z\cup z=\int w_2\cup z$, and $z\cup w_2$ differs from $w_2\cup z$ by the coboundary
$\delta(z\cupone w_2)$. The additional term therefore takes the same value on every $b$ that
obeys the constraint. The value thus depends on the backgrounds alone, and it factors out of
the sum over $b$. We found that it agrees with $T^E$ on every background we tested.
The remaining $61$ classes mix $a$ and $b$, and we have not analyzed them.

\section{Boundaries and Symmetries}
\label{app:symbd}

Here we explain the criterion used in Section~\ref{sec:bd-forms}. A boundary preserves a symmetry when the symmetry operator stays topological after it ends on the boundary. We first derive this for a continuous symmetry with a conserved current. We then reformulate it in terms of a background gauge field and apply it to the $\Z_2$ gauge theory, which has no current.

\subsection{Conserved currents}
\label{sec:sb-current}

Let $J^\mu$ be the conserved current of a $U(1)$ symmetry on a $d$-dimensional spacetime $M$, with $\partial_\mu J^\mu=0$ away from charged operators. The symmetry operator on a surface $\Sigma$ of codimension one is
\begin{align}
U_\alpha(\Sigma)=\exp\Big(i\alpha\int_\Sigma J^\mu\,d\Sigma_\mu\Big)\,.
\label{eq:sb-U}
\end{align}
When $\Sigma$ is moved to a nearby $\Sigma'$, the divergence theorem over the region between them shows that $U_\alpha$ does not change unless a charged operator is crossed.

Let now $M$ have a boundary $\partial M$ with outward unit normal $\hat n^\mu$. Let $\Sigma$
end on $\partial M$, and move it to $\Sigma'$ that also ends on $\partial M$. The region $R$
between them has three faces, $\Sigma$, $\Sigma'$ and the strip $D\subset\partial M$ between
the two ends. We orient $\Sigma$ and $\Sigma'$ from $\Sigma$ toward $\Sigma'$. If $R$
contains no charged operator, the divergence theorem gives
\begin{align}
\int_{\Sigma'}J^\mu\,d\Sigma_\mu-\int_{\Sigma}J^\mu\,d\Sigma_\mu
=-\int_D\hat n_\mu J^\mu\,dS\,.
\label{eq:sb-three}
\end{align}
The left side is the change of the exponent of $U_\alpha$ when its end moves along the
boundary. The right side is the flux that leaves $M$ through $D$. There are three cases.

If $\hat n_\mu J^\mu=0$ on $\partial M$, the end of $U_\alpha$ moves freely. The charge does not leak through the boundary, and the boundary preserves the symmetry. 
If $\hat n_\mu J^\mu\neq0$, the operator changes when its end moves. We say that the end is pinned. The charge leak through the boundary, and the boundary breaks the symmetry. Finally the boundary may carry a current $j_\partial^i$ of its own with
\begin{align}
\hat n_\mu J^\mu\big|_{\partial M}=\partial_i j_\partial^i\,,
\label{eq:sb-bc}
\end{align}
where $i$ runs along $\partial M$. The modified operator
\begin{align}
\widetilde U_\alpha(\Sigma)=\exp\Big(i\alpha\Big[\int_\Sigma J^\mu\,d\Sigma_\mu
+\int_{\partial\Sigma}j_\partial^i\,d\sigma_i\Big]\Big)
\label{eq:sb-Ut}
\end{align}
is then topological, since the change of the second term cancels the right side of
\eqref{eq:sb-three}. The boundary factor is a topological junction. The symmetry operator ends on the boundary in this case as well, and the symmetry is preserved.

The same criterion can be read from a charged operator. If a charged operator ends on a
boundary operator of the same charge, the charge moves into the boundary current as in
\eqref{eq:sb-bc}. If it ends on the identity operator, the charge disappears and the symmetry is broken. The criterion concerns the boundary condition. Whether the boundary vacuum breaks a preserved symmetry spontaneously is a separate question. More precisely, it does not depend on how the boundary condition arises microscopically. A charged operator may end on the identity operator for various reasons. One of them is the Higgs mechanism, where a charged field on the boundary condenses and the charged operator ends on it. We see an example in
Section~\ref{sec:bd-interp}. There a boundary Ising field charged under the bulk gauge field
orders, and the line $W$ ends on the resulting $e$-condensed boundary.

\subsection{Background gauge fields}
\label{sec:sb-bg}

The above criterion can be also understood without reference to the current. This formulation can apply to finite symmetries. Let $A_\mu$ be a background gauge field coupled to the current $i\int_M A_\mu J^\mu\,d^dx$. The flat background supported on $\Sigma$ with holonomy $\alpha$ across it inserts $U_\alpha(\Sigma)$. 
Let $\lambda$ be the function equal to $\alpha$ in the region $R$ and zero outside. The gauge
transformation $A\to A+d\lambda$ moves the support from $\Sigma$ to $\Sigma'$. When $R$ touches
the boundary, $\lambda=\alpha$ on the strip $D$. Moving the end of the symmetry operator along
the boundary is therefore a background gauge transformation whose parameter does not vanish on
the boundary.

Under such a transformation the coupling changes by
\begin{align}
i\int_M\partial_\mu\lambda\,J^\mu\,d^dx
=-i\int_M\lambda\,\partial_\mu J^\mu\,d^dx+i\int_{\partial M}\lambda\,\hat n_\mu J^\mu\,dS\,.
\label{eq:sb-ward}
\end{align}
The first term vanishes by current conservation. The second vanishes for every $\lambda$
exactly when $\hat n_\mu J^\mu=0$ on $\partial M$. If \eqref{eq:sb-bc} holds instead, it is
cancelled by the boundary coupling $i\int_{\partial M}A_i\,j_\partial^i\,dS$. The boundary thus preserves the symmetry when the partition function is invariant under background gauge transformations that do not vanish on the boundary.

\subsection{The $\Z_2$ gauge theory}
\label{sec:sb-z2}

Let us apply the criterion to the $\Z_2$ gauge theory \eqref{eq:Smin} at $E=F=0$. The surface $U$ generates the $U$-symmetry $a\to a+\nu$ and the line $W$ generates the $W$-symmetry $b\to b+\mu$, as in Section~\ref{sec:bd-forms}. There is no current. Its role is played by $b$ for the surface and by $a$ for the line. The sum over $a$ imposes $\delta b=0$, and the sum over $b$ imposes $\delta a=0$. We assume that the sums impose these constraints on every simplex, as explained in Section~\ref{sec:bd-interp}.

Let a surface $\Sigma$ end on $N_3$ along a curve $C$, and move it to $\Sigma'$ with the end curve $C'$. Let $V$ be the three-chain between them, with the faces $\Sigma$, $\Sigma'$ and the strip $D\subset N_3$ between $C$ and $C'$. Integrating $\delta b=0$ over $V$ gives
\begin{align}
0=\int_V\delta b=\int_{\Sigma'}b+\int_\Sigma b+\int_D B \pmod 2\,,
\label{eq:sb-stokes}
\end{align}
which is \eqref{eq:fm-UU}. This is the $\Z_2$ version of \eqref{eq:sb-three}, with $B$ in place of $\hat n_\mu J^\mu$. Orientations play no role modulo two. The relation \eqref{eq:fm-WW} follows from $\delta a=0$ in the same way.

The three cases of Section~\ref{sec:sb-current} now read as follows. If $B=0$, the end curve moves freely and the $U$-symmetry is preserved. If $B$ is free on $N_3$, the end curve is pinned and the $U$-symmetry is broken. If $B=\delta\ell$ for a one-cochain $\ell$ on $N_3$, the dressed surface
\begin{align}
\widetilde U(\Sigma)=(-1)^{\int_\Sigma b+\int_C\ell}
\label{eq:sb-Ud}
\end{align}
moves freely by \eqref{eq:sb-stokes}, and the $U$-symmetry is preserved. The boundary line $(-1)^{\int_C\ell}$ is the junction of \eqref{eq:sb-Ut}. It also makes the open surface gauge invariant. Under $b\to b+\delta\Lambda$ the bare surface changes by $(-1)^{\int_C\Lambda}$, which is cancelled by $\ell\to\ell+\Lambda|_{N_3}$. The toric-code wall of Section~\ref{sec:bd-forms} is of this type. At $E=0$ its boundary equations \eqref{eq:fm-alleom} give $B=dy$, or $B=\delta y$ on cochains, and the dynamical field $y$ on the wall plays the role of $\ell$.

The background gauge field formulation of the criterion can be used for the electric symmetry, which has no operator of its own in the infrared. A flat $F$ dual to a surface $\Sigma$ inserts $U(\Sigma)$, since $\int_{M_4}F\cup b=\int_\Sigma b$. The background gauge transformation $F\to F+\delta\nu$ with $a\to a+\nu$ move this surface, as in Section~\ref{sec:sb-bg}. Its end moves along $N_3$ when $\nu$ does not vanish there. The same holds for the shift of the lift of $E$ together with $b\to b+\lambda$, which is the case studied in Section~\ref{sec:bd-forms}.

\newpage

\bibliographystyle{JHEP}
\bibliography{refs}

\end{document}